\documentclass[11pt,a4paper]{article}

\usepackage[english]{babel}
\usepackage[T1]{fontenc}
\usepackage{lmodern,microtype}
\usepackage[margin=25mm]{geometry}
\usepackage{amsmath,amssymb,amsthm}
\numberwithin{equation}{section}

\usepackage{booktabs,xcolor}
\usepackage[xcolor]{mdframed}
\mdfdefinestyle{algo}{linecolor=blue!45!black,outerlinewidth=1.2pt,
  innertopmargin=8pt,innerbottommargin=8pt,innerrightmargin=10pt,
  innerleftmargin=10pt,leftmargin=0pt,rightmargin=0pt}

\usepackage{hyperref}
\hypersetup{hypertexnames=false,colorlinks=true,linkcolor=blue!45!black,citecolor=blue!45!black,
 urlcolor=blue!55!black,pdftitle={Auxiliary fields from the BV master action}}

\newif\ifcomments \commentsfalse
\newcommand{\authorcomment}[3]{\ifcomments{\color{#1}[\textbf{#2: #3}]}\fi}
\newcommand{\commentO}[1]{\authorcomment{blue}{O}{#1}}     

\theoremstyle{plain}
\newtheorem{proposition}{Proposition}[section]

\theoremstyle{definition}

\theoremstyle{remark}

\newcommand{\im}{\mathrm{i}}
\newcommand{\cN}{\mathcal{N}}
\newcommand{\R}{\mathbb{R}}
\newcommand{\C}{\mathbb{C}}
\newcommand{\HH}{\mathbb{H}}
\newcommand{\OO}{\mathbb{O}}
\newcommand{\CP}{\mathbb{CP}}
\newcommand{\one}{\mathbf{1}}

\DeclareMathOperator{\rank}{rank}

\title{Auxiliary fields from the BV master action}
\author{Ond\v{r}ej Hul\'ik$^{a,b}$ \quad Pietro Antonio Grassi$^{c,d}$\\[6pt]
{\small\normalfont $^a$Institute for Mathematics, Ruprecht-Karls-Universit\"at Heidelberg,}\\
{\small\normalfont 69120 Heidelberg, Germany}\\
{\small\normalfont $^b$Department of Theoretical Physics and Astrophysics, Faculty of Science, Masaryk University,}\\
{\small\normalfont Kotl\'a\v{r}sk\'a 2, 611 37 Brno, Czechia}\\
{\small\normalfont $^c$Universit\`a del Piemonte Orientale,}\\
{\small\normalfont viale T.~Michel 11, 15121 Alessandria, Italy}\\
{\small\normalfont $^d$INFN, Sezione di Torino, via P.~Giuria 1, 10125 Torino, Italy}\\[6pt]
{\small\normalfont\href{mailto:ondra.hulik@gmail.com}{\texttt{ondra.hulik@gmail.com}}}, 
{\small\normalfont\href{mailto:pietro.grassi@uniupo.it}
{\texttt{pietro.grassi@uniupo.it}}}}

\date{}

\begin{document}
\maketitle

\begin{abstract}
In this paper we study how to recover auxiliary fields from an on-shell supersymmetry algebra and its BV master action. Eliminating the auxiliary fields leaves behind a term quadratic in the fermion antifields. We ask when this term admits a factorization which works simultaneously for a linear space of supercharges. We keep the component fields and their on-shell transformations fixed and allow for algebraic bosonic auxiliaries with a constant quadratic action and couplings linear in the supersymmetry ghosts.

For the free four-dimensional $\cN=2$ hypermultiplet the usual complexified $\cN=1$ subalgebra cannot be extended by any further generator, while a different choice of generators allows for five. We prove that five is maximal and classify the six complex orbits under the connected symmetry group. In Lorentz signature there are two real orbits which attain the same bound with four real auxiliary components. For ten-dimensional super Yang--Mills we recover the bound of nine real supercharges and give a complex example in which seven independent couplings fail to span the required auxiliary directions. Finally, we compare the auxiliary fields required by a single square-zero supercharge before and after scalar--tensor duality.
\end{abstract}
\begingroup\small\setlength{\parskip}{0pt}\let\originaladdspace\addvspace
\renewcommand{\addvspace}[1]{\originaladdspace{.42em}}
\vfill\eject
\tableofcontents\endgroup\clearpage

\section{Introduction}
It is often the case that the supersymmetry transformations of the physical fields are known but their algebra closes only upon using the equations of motion. In this situation it is natural to ask which auxiliary fields would restore the closure. Furthermore, if we already have a set of auxiliary fields that works for four supercharges, we would like to know if we can keep it and add a fifth one.

For the free four-dimensional $\cN=2$ hypermultiplet the answer to the second question depends on which four supercharges we start with. The familiar description by two chiral multiplets leaves no room for a fifth generator within the class of extensions considered here. If we start with the four generators of one chirality instead, there is room for precisely one more. To understand this difference it is useful to first follow an auxiliary field through its elimination.

The Batalin--Vilkovisky (BV) formalism~\cite{BV81,HenneauxTeitelboim,GomisParisSamuel,GrassiHulik2024} is a natural place to look. In the presence of rigid ghosts the antifields couple to the supersymmetry variations~\cite{BBOW1990,BHW1996,BHW1997}. If a fermion transforms into an auxiliary field $F$, the latter has a source even when it is decoupled from the original classical action. For one real auxiliary field the entire calculation is particularly simple as it reads
\[
 \tfrac12 F^2+(\psi^*n)F
 \quad\longrightarrow\quad -\tfrac12(\psi^*n)^2 .
\]
The term on the right is precisely of the type that restores the master equation when the algebra closes on shell. Quadratic external sources were used in~\cite{Maggiore:1994xw} to implement the symmetry of $\cN=2$ Yang--Mills theory coupled to matter, and the passage from off-shell to on-shell supersymmetry by BV integration can be found in~\cite[Sec.~4.3]{LosevLysov}. In this paper we are interested in the inverse problem. Namely, given the quadratic term and the on-shell transformations, we wish to recover $F$ and its supersymmetry transformation.

For several auxiliary fields we are led to a factorization
\[
 M(\gamma)=-N(\gamma)\Omega^{-1}N(\gamma)^{\mathsf T}
\]
of the coefficient of the quadratic antifield term, where $\gamma$ is the commuting supersymmetry ghost and $\Omega$ is the auxiliary quadratic form. For a single complex value of the ghost this is fairly straightforward, as any symmetric matrix admits a rank-sized factorization. This does not explain, however, why it is so difficult to find auxiliary fields for extended supersymmetry.

The difficulty is due to the fact that each column of $N$ has to be linear in $\gamma$. In particular the coupling of an auxiliary field to the sum of two supercharges is already fixed by its couplings to the two summands. It is therefore natural to ask how large a space of supercharges we can accommodate simultaneously. Throughout each calculation we keep the component fields, their on-shell transformations and the supersymmetry algebra fixed. We should keep this in mind when comparing with the counting arguments of~\cite{SiegelRocek} and with constructions using additional fields or central charges.

Our main application is the classification of all five-dimensional choices for the free hypermultiplet in Section~\ref{hyper}. One example is given by the scalar and four vector generators familiar from twisted matter~\cite{Geyer}. We show that every admissible five-plane has a common algebraic form and that no six-plane works. Once we restore the distinction between left and right Weyl spinors, the solutions separate into six orbits under the connected complex symmetry group. Two of these types admit Lorentzian real forms. In each of them a distinguished four-dimensional subspace squares along one translation, which is null in one case and timelike in the other.

In ten dimensions the quadratic term and its seven-dimensional image were studied in \emph{Materializing Superghosts}~\cite{AKLL2007}, where the auxiliary space varies with the ghost. Commuting spinor ghosts of this type also appear in the pure spinor superstring, where the pure spinor constraint can be relaxed by adding further ghosts~\cite{GPPvN2002} and where lower-dimensional analogs exist~\cite{GrassiWyllard2005}. Here we recover the nine-supercharge construction of~\cite{Berkovits1993,Evans1994a,BBBM2007} with ordinary auxiliary fields. Having chosen a time direction, we can bring the BV coefficient to the same form as in supersymmetric quantum mechanics. This gives a direct proof of the known bound of nine real supercharges~\cite{Berkovits1993} and also a test for a proposed nine-plane. Over the complex numbers we exhibit a nine-plane on which seven independent linear couplings exist but their values fail to span the required image.

The paper is organized as follows. In Section~\ref{method} we develop the reconstruction, starting with the example of a particle. In Sections~\ref{particle} and~\ref{familiar} we discuss supersymmetric quantum mechanics and some familiar field multiplets. Having treated the hypermultiplet in Section~\ref{hyper} and ten-dimensional super Yang--Mills theory in Section~\ref{sym}, we return to a single supercharge in Section~\ref{single}. There we will see that the rank of the quadratic term can distinguish even two dual on-shell descriptions.

\section{Reconstruction of auxiliary fields}\label{method}
\subsection{An example from quantum mechanics}
To motivate this section let us discuss a simple example. We take a real boson $x$ and two real fermions $\psi_i$ with
\[
 S_0=\int dt\,(\tfrac12\dot x^2-\tfrac12\psi^{\mathsf T}\dot\psi),
 \qquad \delta_\gamma x=\gamma^{\mathsf T}\psi,\qquad
 \delta_\gamma\psi=\gamma\dot x ,
\]
where we suppress translations for the moment. For a fixed nonzero real $\gamma$ the boson $x$ transforms into the component of $\psi$ along $\gamma$, while the perpendicular combination $\tilde\gamma^{\mathsf T}\psi$, with $\tilde\gamma=(\gamma_2,-\gamma_1)^{\mathsf T}$, is annihilated. Indeed we have
\[
 \delta_\gamma^2 x=|\gamma|^2\dot x,\qquad
 \delta_\gamma^2\psi=|\gamma|^2\dot\psi-
 \tilde\gamma\tilde\gamma^{\mathsf T}\dot\psi .
\]
In both expressions the first term is proportional to a translation, with parameter $|\gamma|^2$. The last term vanishes by the fermion equation. In the master action the same direction occurs in $-\tfrac12(\psi^*\tilde\gamma)^2$. Replacing this square by $\tfrac12 F^2+(\psi^*\tilde\gamma)F$ tells us to add $\tilde\gamma F$ to the fermion variation. To supply the missing term we have to take
\[
 \delta_\gamma\psi=\gamma\dot x+\tilde\gamma F,\qquad
 \delta_\gamma F=\tilde\gamma^{\mathsf T}\dot\psi .
\]
The closure on $x$ is preserved by orthogonality, and since the two vectors have equal length we get $\delta_\gamma^2 F=|\gamma|^2\dot F$. This is the $(1,2,1)$ multiplet.

\subsection{The extended master action}
Let us now introduce the general setup. We write $\{Q_\alpha,Q_\beta\}=f^m_{\alpha\beta}P_m$. The constant ghosts are an even spinor $\gamma^\alpha$ and an odd vector $c^m$, both of ghost number one, and we define
\[
 v^m=\tfrac12 f^m_{\alpha\beta}\gamma^\alpha\gamma^\beta,\qquad
 s\gamma=0,\quad sc^m=-v^m.
\]
Here $s=(S,\,\cdot\,)$ is the BV differential, i.e.\ the antibracket with the master action $S$ given in~\eqref{master} below. Our conventions for the antibracket are collected in Appendix~\ref{app:conventions}. On the constant ghosts $s$ encodes the supersymmetry algebra, while on the fields it generates the supersymmetry variations, translations and gauge transformations with the ghosts as parameters, together with terms proportional to the antifields. We reserve $\omega$ for the gauge ghost. On fields $\delta_\gamma$ denotes the rigid variation alone. Thus for a nongauge theory $(\delta_\gamma+c^m\partial_m)^2$ with the ghost differential included acts as $\delta_\gamma^2-v^m\partial_m$.

From now on we work in components, with a fixed set of component fields and fixed on-shell transformations, and we restrict $\gamma$ to a real or complex linear subspace $W$. We write $\Phi$ for all the original fields and ghosts, including the translation ghost. Among them $\psi$ denotes the fermions to which we will couple the auxiliary bosons. As an input we take a solution of the classical master equation of the form
\begin{equation}\label{master}
 S=S_0+\langle\Phi^*,R(\Phi)\rangle+
 \tfrac12\langle\psi^*,M(\gamma)\psi^*\rangle .
\end{equation}
Here $R(\Phi)$ denotes the on-shell transformation of $\Phi$. On a physical field $\phi$ it reads
\[
 R(\phi)=\delta_\gamma\phi+c^m\partial_m\phi+(\text{gauge transformation with parameter }\omega),
\]
where the last term is absent in a theory without gauge symmetries. On the constant ghosts we have $R(\gamma)=0$ and $R(c^m)=-v^m$, and $R(\omega)$ is the transformation of the gauge ghost. The source pairing includes integration for local fields and the term $-c^*_mv^m$ for the constant ghosts. We assume that $M$ is an algebraic symmetric matrix, quadratic in $\gamma$ and independent of the fields and of all other ghosts, and that there are no further antifield terms. It should be noted that more general rigid extensions can require additional ghosts~\cite{BHW1997}.

Let us denote by $s_0$ the antifield-independent part of $s$, so that $s_0\Phi=R(\Phi)$. With the left derivatives of Appendix~\ref{app:conventions} the BV variation of $\psi$ is $s_0\psi+M\psi^*$, and $s\psi^*$ at zero antifields is the fermionic Euler derivative $E_\psi$ of $S_0$. As $s\gamma=0$, the antifield-independent part of the BV square and the invariance equation give
\begin{equation}\label{defect}
 s_0S_0=0,\qquad s_0^2\psi=-M E_\psi,\qquad
 s_0^2\Phi^I=0\quad(\Phi^I\ne\psi).
\end{equation}
We see that $M$ records precisely which equations of motion enter the square. In the example of the particle we have $E_\psi=-\dot\psi$ and $M=-\tilde\gamma\tilde\gamma^{\mathsf T}$.

\subsection{Eliminating and restoring the auxiliary fields}
As we saw in the example of the particle, the quadratic term in~\eqref{master} is of the type that an auxiliary field leaves behind once it is eliminated. We would now like to reverse this procedure in general, i.e.\ to find auxiliary fields whose elimination produces $M$. To this end we take a set of bosonic auxiliary fields $F$ of ghost number zero with the classical term $\tfrac12\langle F,\Omega F\rangle$, where $\Omega$ is a constant nonsingular symmetric pairing. A classical source for $F$ can be removed by completing the square, as we illustrate in Section~\ref{familiar}. The only change we allow in the original variations is an addition of $N(\gamma)F$ to $s_0\psi$, where $N$ is linear in $\gamma$, field independent and contains no derivatives. In an antifield-linear extension the last term of~\eqref{master} is therefore replaced by
\[
 \tfrac12\langle F,\Omega F\rangle+\langle\psi^*,NF\rangle+
 \langle F^*,\widehat s F\rangle .
\]
Here $\widehat s$ denotes the transformations of the extended theory, which includes the auxiliary fields $F$. On the original fields and ghosts it agrees with $s_0$, except that $\widehat s\psi=s_0\psi+NF$. The variation $\widehat sF$ is not known at this point and we determine it below. In analogy with $\delta_\gamma$ we write $\widehat\delta$ for the rigid supersymmetry part of $\widehat s$, with translations and gauge transformations removed.

To eliminate the auxiliary BV pair~\cite{Parent,LosevLysov} we set $F^*=0$ and impose stationarity along that slice. The solution is $F=-\Omega^{-1}N^{\mathsf T}\psi^*$. Derivatives of this solution drop out by stationarity and so does the auxiliary contribution to the antibracket. Thus the reduction preserves the master equation, and in order to recover~\eqref{master} we need
\begin{equation}\tag{F1}\label{F1}
 M=-N\Omega^{-1}N^{\mathsf T}.
\end{equation}

The reduction discarded the entire term containing $F^*$ and we have to recover it by other means. To this end we first prescribe how $F$ transforms under translations and gauge transformations. We denote this part of its variation by $\rho F$. It is linear in $F$ and reads
\[
 \rho F=c^m\partial_mF-\omega^aT_aF ,
\]
where $T_a$ are the gauge generators in the representation carried by $F$. Without gauge symmetries only the translation $c^m\partial_mF$ is present. We assume that $\rho$ preserves the integrated quadratic form and allow only for an additional $F$-independent term $L$. Varying the classical action then leaves
$\langle F,N^{\mathsf T}E_\psi+\Omega L\rangle$. Invariance for arbitrary $F$ fixes $L$ and we get
\begin{equation}\label{rebuild}
 \widehat s\psi=s_0\psi+NF,\qquad
 \widehat s F=-\Omega^{-1}N^{\mathsf T}E_\psi+\rho F .
\end{equation}
It should be noted that this is unique only once $\rho$ is fixed in advance. Invariance alone would allow for additional infinitesimal rotations of the auxiliary fields.

\subsection{Closure on the auxiliary fields}\label{closure}
We start without gauge symmetries, so that $\rho=c^m\partial_m$. Let $\Delta$ be the odd variation on the original variables defined by $\Delta\psi=NF$ and zero on every other generator. We always prolong variations to derivatives by $\Delta(\partial_m\psi)=\partial_m(NF)$ and use the graded Leibniz rule. In particular
$\Delta(c^m\partial_m\psi)=-c^m\partial_m(NF)$,
which cancels the translation in $N\widehat s F$. The remaining square on $\psi$ is
\[
 \widehat s^2\psi=-(M+N\Omega^{-1}N^{\mathsf T})E_\psi+
 \Delta(\delta_\gamma\psi).
\]
On every other physical field only the variation of the old rigid rule remains. Thus the second condition reads
\begin{equation}\tag{F2}\label{F2}
 \Delta(\delta_\gamma\phi)=0\quad
 \text{for every original physical field $\phi$ and arbitrary $F$.}
\end{equation}
In other words, if we replace $\psi$ by $\psi+NF$ in the on-shell variation $\delta_\gamma\phi$, the term linear in $F$ has to vanish. For the particle it says $\gamma^{\mathsf T}\tilde\gamma=0$.

It remains to check the closure on $F$ itself, which turns out to be automatic. Suppose that $\widehat s^2$ vanishes on all the original fields and ghosts, that the variations are polynomial in $\gamma$ and that $N$ has full column rank at generic points of $W$. Then $\widehat s^2F=0$. To see this we note that the square of an odd derivation is an even derivation. As such it kills every local expression in the original generators and their derivatives. Associativity of the composition now gives
\[
 0=[\widehat s^2,\widehat s]\psi
 =\widehat s^2(s_0\psi+NF)=N\widehat s^2F .
\]
To conclude we have to remove the matrix $N$, which in general has more rows than columns. Since its columns are independent at generic $\gamma$, we can select as many rows as there are columns in such a way that the resulting square matrix $N_0(\gamma)$ has a determinant which is a nonzero polynomial in $\gamma$. The selected rows give $N_0\,\widehat s^2F=0$. Let $\operatorname{adj}N_0$ be the transposed matrix of cofactors, which is polynomial in $\gamma$ and satisfies $(\operatorname{adj}N_0)N_0=(\det N_0)\one$. Multiplying by it we obtain $(\det N_0)\,\widehat s^2F=0$. Multiplication by a nonzero scalar polynomial is injective on polynomials with coefficients in the local field algebra, even with odd ghosts, as we can see by expanding in a vector space basis of the coefficients. The identity therefore holds also where the rank drops.

\paragraph{The reconstruction criterion.}
We can now collect the conditions. We consider a theory without gauge symmetries, whose component fields and on-shell transformations are fixed and commute with translations, and whose master action is of the form~\eqref{master}. We extend it by the ansatz above and denote $r=\rank_{\rm gen}M|_W$. An off-shell extension by $r$ auxiliary fields reducing to~\eqref{master} exists if and only if there are $r$ columns $N$ and a pairing $\Omega$ satisfying~\eqref{F1} and~\eqref{F2} on $W$. Its variations are given by~\eqref{rebuild} with the other generators unchanged.

Indeed the reduction gives~\eqref{F1}, invariance fixes the inhomogeneous variation, and the square on the original fields then requires~\eqref{F2}. Conversely, the same calculations give invariance and closure on those fields. The rigid ghost differential is unchanged. The inequalities $\rank M\leq\rank N\leq r$ imply generic injectivity, so the argument above gives the last square. Invariance and nilpotence are the two coefficients of the master equation for the antifield-linear extension. The rank inequality also tells us that fewer than $r$ auxiliaries cannot work.

Note that we never need to invert a kinetic operator. For a larger auxiliary sector $N$ need not be injective and the closure on $F$ can fail, as we will see in Section~\ref{particle}.

\paragraph{Compatibility from the master equation.}
The BV variation of any original generator $Z$ outside $\psi$ contains no antifields. The coefficient linear in $\psi^*$ in $s^2Z$ therefore gives the identity
$\Delta_{M\psi^*}(s_0Z)=0$, where the subscript specifies the variation of $\psi$. At generic ghosts a minimal factorization has $\mathrm{im}\,N=\mathrm{im}\,M$. Every change $NF$ can then be written as $M\psi^*$, including its derivatives, since these matrices are constant in spacetime. By polynomiality we get $\Delta(s_0 Z)=0$ everywhere. Thus for nongauge multiplets in which $\delta_\gamma\psi$ is independent of $\psi$ the condition~\eqref{F1} alone suffices at minimal rank. In practice, however,~\eqref{F2} is still easier to solve.

For $\psi$ itself the BV square also differentiates the antifield term. This makes a difference for nonlinear actions, as we show on a small algebraic example in Appendix~\ref{nonlinear}.

\paragraph{Gauge theories.}
The same calculation gives a useful test even if we do not separate out translations or gauge transformations. Assuming~\eqref{master}, $s_0\gamma=0$ and~\eqref{F1}, we obtain exactly
\begin{equation}\label{gaugecheck}
 \widehat s^2\psi=\Delta R(\psi)+N\rho F,\qquad
 \widehat s^2\Phi^I=\Delta R(\Phi^I)\quad(\Phi^I\ne\psi).
\end{equation}
Thus both right hand sides have to vanish, the second one for \emph{all} the remaining original fields and ghosts. With a pairing preserved by $\rho$ this test together with generic injectivity suffices by the argument above. The ordinary gauge terms cancel by equivariance. Namely, if $s_0\psi$ contains $-\omega^a T_a\psi$, its variation is $+\omega^a T_aNF$, which is canceled by the corresponding term in $N\rho F$. A field-dependent parameter $\Lambda$ in $s_0\omega$ contributes $\Delta\Lambda$. In super Yang--Mills theory this vanishes because $\Lambda$ depends only on the connection. Reducible systems require a check at every ghost level. If additional antifield blocks occur, we have to rederive~\eqref{defect} first and the criterion does not apply as stated.

\subsection{Off-shell extension of the action}
In practice we construct the off-shell extension of the BV action in two steps. First we find all columns allowed by~\eqref{F2}, and then we determine their pairing from~\eqref{F1}. In the common case the bosons $b$ transform into the fermions as $\delta_\gamma b=A(\gamma)\psi$, with $\delta_\gamma\psi$ independent of the fermions. Then~\eqref{F2} can be imposed on one column at a time. For a column $n(\gamma)=n_\alpha\gamma^\alpha$ and $A=A_\alpha\gamma^\alpha$ it reads $A_{(\alpha}n_{\beta)}=0$, which is linear in $n$. We collect a basis of its solutions into a matrix $P(\gamma)$. Every admissible coupling is then $N=PB$ for a constant matrix $B$, and~\eqref{F1} becomes the linear equation
\begin{equation}\label{gram}
 M=-PGP^{\mathsf T},\qquad G=G^{\mathsf T},
\end{equation}
where $G=B\Omega^{-1}B^{\mathsf T}$. We solve it for $G$ by comparing the coefficients of the ghosts. Conversely, a symmetric $G$ of rank $d$ can be written as $B\Omega^{-1}B^{\mathsf T}$ with $d$ columns by restricting to its nondegenerate part. Over $\C$, or over $\R$ when the signature of $\Omega$ is not prescribed, this solves the problem. Prescribing the signature or minimizing $d$ imposes further constraints, and in gauge theories the decomposition has to respect gauge equivariance. A solution of~\eqref{gram} of rank $r$ gives the minimal completion of Section~\ref{closure}. A solution of higher rank, however, does not tell us whether a minimal one exists.

There is a useful test even before we solve~\eqref{gram}, namely at every ghost we must have $\mathrm{im}\,M(\gamma)\subseteq\mathrm{im}\,P(\gamma)$. It is useful to note at this point that independent linear columns may have dependent values at a given ghost, so that the number of solutions of~\eqref{F2} alone does not settle the question. We will use this fact twice. Finally, if we want to keep only a subspace $W$ of supercharges, we have to solve~\eqref{F2} anew on $W$. Restricting the solutions found on a larger space can miss all the new ones.

\section{Supersymmetric quantum mechanics}\label{particle}
In this section we keep the action and transformations of our first example, now with $n$ real fermions and $\gamma\in\R^n$. The square on $\psi$ is $\gamma\gamma^{\mathsf T}\dot\psi$ and thus
\[
 -M(\gamma)=|\gamma|^2\one-\gamma\gamma^{\mathsf T}.
\]
At fixed nonzero $\gamma$ this selects the $n-1$ fermions perpendicular to $\gamma$. With a positive auxiliary action the problem boils down to completing $\gamma$ to an orthogonal basis of equal lengths, with every vector linear in $\gamma$.

\paragraph{A factorization for every number of supercharges.}
Compatibility of $A\gamma$ means $A^{\mathsf T}=-A$. If we take all elementary rotations, we obtain Lagrange's identity
\[
 -M=\sum_{i<j} n_{ij}n_{ij}^{\mathsf T},\qquad
 n_{ij}=\gamma_j e_i-\gamma_i e_j .
\]
It is natural to introduce antisymmetric auxiliaries $F_{ij}$ with
\[
 \delta_\gamma\psi_i=\gamma_i\dot x+F_{ij}\gamma_j,\qquad
 \delta_\gamma F_{ij}=\gamma_j\dot\psi_i-\gamma_i\dot\psi_j .
\]
The closure on $x,\psi$ follows immediately. On the auxiliaries, however, we find
$\delta_\gamma^2 F_{ij}=\gamma_j\gamma_k\dot F_{ik}-\gamma_i\gamma_k\dot F_{jk}$.
Let us choose a frame in which $\gamma$ points along the first axis. The square then translates $F_{1j}$ and annihilates all $F_{ij}$ with $i,j>1$. These extra fields are precisely the ones which do not appear in $F\gamma$.

\paragraph{Three supercharges.}
For three fermions we can write $F\gamma=f\times\gamma$. Then $\delta_\gamma f=\gamma\times\dot\psi$ and
\[
 \delta_\gamma^2 f=|\gamma|^2\dot f-\gamma(\gamma^{\mathsf T}\dot f).
\]
We see that the failure of closure has moved to the auxiliaries. We could try to keep just two of them. The square matrix $[\gamma\mid n_1\mid n_2]$ would then have orthogonal rows of length $|\gamma|$ and hence also orthogonal columns of that length. Already $n_1=A\gamma$ would require a skew orthogonal matrix of odd size. This is impossible, as every real skew matrix of odd size is singular. This rules out the $(1,3,2)$ completion. Note that we make no claim about other field contents.

\paragraph{Division algebras.}
For $n=4$ we regard $\gamma$ as a quaternion. The three vectors $\gamma\mathbf i,\gamma\mathbf j,\gamma\mathbf k$ then solve the problem. Writing $F$ as an imaginary quaternion we get
\[
 \delta_\gamma x=\mathrm{Re}(\bar\gamma\psi),\qquad
 \delta_\gamma\psi=\gamma(\dot x+F),\qquad
 \delta_\gamma F=\mathrm{Im}(\bar\gamma\dot\psi).
\]
The real direction contains $\dot x$ and the imaginary directions contain the auxiliaries. The same formulas work for the octonions. Indeed left multiplication is a scaled isometry by multiplicativity of the norm, and alternativity gives $\gamma(\bar\gamma u)=|\gamma|^2u$.

Conversely, let us define $U(\gamma)=[\gamma\mid N(\gamma)]$. In a minimal completion we have
\[
 UU^{\mathsf T}=|\gamma|^2\one_n,\qquad
 |U(\gamma)z|^2=|\gamma|^2|z|^2 ,
\]
which is a composition of two sums of $n$ squares. By Hurwitz's theorem~\cite{Baez2002} this is possible precisely for $n=1,2,4,8$, realized by $\R,\C,\HH,\OO$.

\paragraph{Restriction to fewer supercharges.}
Let us now keep all $n$ fermions and $n-1$ auxiliaries but restrict $\gamma$ to a real $\nu$-plane. We need an orthogonal multiplication $\R^\nu\times\R^n\to\R^n$. Its value on the first unit vector of the second factor is an isometric embedding of $\R^\nu$. By a fixed orthogonal change of the output we can identify this embedding with the prescribed inclusion, which gives the required first column. The largest $\nu$ for which such a multiplication exists is given by the Hurwitz--Radon theorem~\cite{Radon}. It depends only on the power of two contained in $n$. Writing $n=(2a+1)2^{4b+e}$ with integers $a,b\ge0$ and $0\le e\le3$, which determines $a,b,e$ uniquely, we have
\begin{equation}\label{HR}
 \nu_{\max}=\rho_{\rm HR}(n),\qquad \rho_{\rm HR}(n)=8b+2^e .
\end{equation}
The function $\rho_{\rm HR}(n)$ is known as the Hurwitz--Radon number of $n$ and it is unrelated to the action $\rho$ on the auxiliary fields in~\eqref{rebuild}. For $n=16$ we have $a=e=0$ and $b=1$, so that $\rho_{\rm HR}(16)=9$. In this case the particle has fifteen auxiliaries. In ten-dimensional Yang--Mills theory nine columns are already prescribed and seven remain to be found.

\section{Familiar off-shell multiplets}\label{familiar}
In this section we review some familiar multiplets and display the terms that determine the auxiliary couplings. The component actions are collected in Appendix~\ref{actions}. Translations and gauge variations are understood.

Let us start with a real scalar multiplet in three dimensions, where $\delta_\gamma\varphi=\gamma^\alpha\psi_\alpha$ and $\delta_\gamma\psi_\alpha=\gamma^\beta\partial_{\alpha\beta}\varphi$. Antisymmetrizing the two free spinor slots in the second variation isolates the Dirac equation. The resulting density is
\[
 -\tfrac12(\psi^{*\alpha}\gamma_\alpha)^2
 \quad\longrightarrow\quad
 \tfrac12 F^2+(\psi^{*\alpha}\gamma_\alpha)F .
\]
Lowering a spinor index plays the role of the quarter turn in the particle example, as $\gamma^\alpha\gamma_\alpha=0$. We obtain
$\delta_\gamma\psi_\alpha=\gamma^\beta\partial_{\alpha\beta}\varphi+\gamma_\alpha F$
and $\delta_\gamma F=\gamma^\alpha\partial_{\alpha\beta}\psi^\beta$.
The missing direction gives the highest component of the superfield $\varphi+\theta^\alpha\psi_\alpha+\theta^1\theta^2 F$.

For a chiral multiplet in four dimensions we have $\delta_\gamma\varphi=\gamma^\alpha\psi_\alpha$ and
$\delta_\gamma\psi_\alpha=\bar\gamma^{\dot\beta}\partial_{\alpha\dot\beta}\varphi$, together with their conjugates. Only a mixed pair of transformations produces a Weyl equation. Let us denote $a=\psi^{*\alpha}\gamma_\alpha$ and its dotted partner $\bar a$. The replacement then reads
\[
 -a\bar a\quad\longrightarrow\quad F\bar F+Fa+\bar F\bar a .
\]
The rank is two at generic ghosts, which gives one complex field on the real slice. We add $\gamma_\alpha F$ to $\delta_\gamma\psi_\alpha$ and take
$\delta_\gamma F=-\bar\gamma^{\dot\beta}\partial^\alpha{}_{\dot\beta}\psi_\alpha$.
Both compatibility equations follow from the antisymmetry of the spinor pairing. Note that either chirality alone already closes on the original fields.

\commentO{Notation: $W$ is also the subspace of supercharges (Sec.~2, 5, 6) and the tensor gauge one-form (Sec.~7.2, App.~B.4). Standard in each place, but consider renaming one of them.} \commentO{Review: $W$ is also the superpotential in the next sentence, so three meanings. Cheapest fix: call the tensor gauge parameter $\Xi$ (Sec.~7.2 and App.~B.4 only; $\Lambda$ is already the field-dependent gauge parameter in Sec.~2.4).}
We can also add a superpotential $W(\varphi)$ to the chiral multiplet. The on-shell fermion variation then contains $-\gamma_\alpha\bar W'$. The superpotential changes the fermion equation through the Yukawa coupling but its coefficient in the square remains unchanged. Equivalently, the extra source $W'$ in the auxiliary equation changes only the constant and linear terms when we complete the square in the BV action. The field reconstructed above vanishes on shell and differs from the usual superfield component $F_{\rm std}=F-\bar W'$ by this shift, as we show in Appendix~\ref{chiralapp}.

Finally, for the vector multiplet of the same $\cN=1$ algebra the gaugino term is a single square, proportional to
$(\gamma\lambda^*-\bar\gamma\bar\lambda^*)^2$ per gauge generator. Its relative sign supplies the opposite phases in $\delta\lambda\supset\im\gamma D$ and $\delta\bar\lambda\supset-\im\bar\gamma D$, whose contributions to the square on the connection cancel. Therefore one real adjoint field suffices. As opposed to the chiral product, this square survives on a single chirality. We will come back to this in Section~\ref{single}.

\section{Five off-shell supercharges for the hypermultiplet}\label{hyper}
Two chiral multiplets supply an off-shell realization of four supercharges. In this section we investigate if we can keep these four and add a fifth one, and if we can do better by choosing the four differently. We work over $\C$ until Section~\ref{real}, with independent dotted and undotted ghosts.

\subsection{Field content and transformations}
The hypermultiplet consists of scalars $q^i$ (a complex $SU(2)_R$ doublet) with conjugates
$\bar q_i$ and two Weyl fermions $\psi_\alpha,\chi_\alpha$ ($SU(2)_R$ singlets) with conjugates,
and $J_{12}=-J_{21}=1$ contracts the $SU(2)_R$ indices. The fields split into two sectors $(q_1,\Psi_1)$ and $(q_2,\Psi_2)$ exchanged by the real structure. Here $q_1=(q^i)$ and $\Psi_1=(\psi,\bar\chi)$, where the sector label should not be confused with the $SU(2)_R$ index. The relative phases are fixed in Appendix~\ref{hyperapp}. Both sectors transform with identical rules. In the first sector they read
\begin{equation}
    \delta q^i = \gamma^{\alpha i}\psi_{\alpha} +  \bar\gamma^{\dot{\alpha} i} \bar{\chi}_{\dot{\alpha}} ,
    \qquad
    \delta \psi_{\alpha} = -\,\bar\gamma^{\dot{\alpha} i} J_{ij}\,\partial_{\alpha \dot{\alpha}} q^{j} ,
    \qquad
    \delta \bar{\chi}_{\dot{\alpha}} = \gamma^{\alpha i} J_{ij}\,\partial_{\alpha \dot{\alpha}} q^{j} .
\label{eq:hyperrules}
\end{equation}

\commentO{Review: notation clash with Sec.~2.5. There $\delta_\gamma b=A\psi$ and $P(\gamma)$ is the basis of solutions of (F2); here $P$ is the scalar variation (the $A$ of Sec.~2.5) and $L$ (in the proof of Prop.~5.1) plays the role of the old $P$. Either rename here or add one sentence saying so.}
In the first sector we write $\Psi=(\psi,\bar\chi)^{\mathsf T}$. The scalar variation is then $\delta q=P\Psi$ with $P=[C\mid\bar C]$, $C_{i\alpha}=\gamma^{\alpha i}$, $\bar C_{i\dot\alpha}=\bar\gamma^{\dot\alpha i}$. We denote the rows of $P$ by $x^{\mathsf T},y^{\mathsf T}$ and define
\[
 D=\iota_y\iota_x\mathrm{vol},\qquad
 J=\begin{pmatrix}0&1\\-1&0\end{pmatrix},\qquad M=\kappa J\otimes D
\]
with $\kappa=1$ in the ordered Weyl basis of Appendix~\ref{hyperapp}, where this form is derived. Here $\mathrm{vol}$ is the constant volume form on the four-dimensional space $\C^4$ of the spinor components $(\psi_1,\psi_2,\bar\chi_{\dot1},\bar\chi_{\dot2})$, in which the rows $x,y$ take values. It is normalized to one on the standard basis and should not be confused with a volume form on spacetime. The symbol $\iota_x$ denotes the contraction with the vector $x$. In components
\[
 D_{IJ}=\epsilon_{IJKL}\,x_Ky_L,\qquad \epsilon_{1234}=1,\qquad I,J,K,L=1,\dots,4 .
\]
Thus the entries of $D$ are, up to sign, the $2\times2$ minors of $P$ built from the two columns other than $I,J$. We refer to them as the complementary minors. A change of basis of $\C^4$ with determinant different from one changes the normalization of $\mathrm{vol}$. The second skew pairing exchanges the two matter sectors, which makes $M$ symmetric. For independent rows the rank of $D$ is two and the rank of $M$ is four. For dependent rows both vanish.

\paragraph{No factorization for all eight supercharges.}
In one sector a linear auxiliary direction $n=Ax+By$ has to satisfy $Pn=0$. For independent variables $x,y$ the mixed coefficients of $x^{\mathsf T}n$ force $B=0$. Then $y^{\mathsf T}Ax=0$ forces $A=0$. The same argument applies to the other sector. Thus at each generic ghost there are two available directions per sector but there is no nonzero linear map selecting one of them over the full space.

\subsection{Adding a fifth supercharge}
\paragraph{Extending the usual four supercharges.}
We choose the conventional $\cN=1$ algebra with rows $(a^{\mathsf T},0)$ and $(0,b^{\mathsf T})$. The two couplings per sector are $(Ja,0)$ and $(0,Jb)$. Their wedge product gives $D$ up to orientation, and we recover the two chiral auxiliaries. Subtracting the old generators from a proposed fifth one we are left with
\[
 P=\begin{pmatrix}a^{\mathsf T}&t p^{\mathsf T}\\ t q^{\mathsf T}&b^{\mathsf T}\end{pmatrix},
 \qquad(p,q)\ne(0,0).
\]
Any extension of a column is of the form $(\lambda Ja+t u,\mu Jb+t w)$. At order $t$ the compatibility requires
\[
 a^{\mathsf T}u+\mu p^{\mathsf T}Jb=0,\qquad
 \lambda q^{\mathsf T}Ja+b^{\mathsf T}w=0 .
\]
Independence of $a,b$ gives $u=w=0$ and $\mu p=\lambda q=0$. At most one direction per sector survives, whereas already the old four-plane requires two per sector. Thus the usual subalgebra is maximal by inclusion.

\paragraph{Four chiral supercharges and a fifth one.}
Let us now set $\bar C=0$. Neither scalar sees $\bar\chi$, so its variation can accommodate two auxiliary directions. We add one antichiral combination $\bar C=t\bar b$ with $\det\bar b\ne0$ and absorb $\bar b$ by a constant change of basis. The cancellation is visible directly in components
\[
 \widehat\delta q=C\psi+t\bar\chi,\qquad
 \widehat\delta\psi=\delta\psi+tF,\qquad
 \widehat\delta\bar\chi=\delta\bar\chi-CF ,
\]
where $F$ is a two-column in this sector. The extra terms in the scalar square are $CtF-tCF$. The other sector supplies two more auxiliaries. Their variations follow from~\eqref{rebuild}, with $N^{\mathsf T}E_\Psi$ in each sector given by $t E_\psi-C^{\mathsf T}E_{\bar\chi}$ in the corresponding basis.

\begin{proposition}\label{prop:five}
Five is the largest complex dimension admitting a solution of~\eqref{F1}--\eqref{F2} for the free massless hypermultiplet with the component fields and transformations~\eqref{eq:hyperrules}. Four complexified auxiliary components suffice.
\end{proposition}
\begin{proof}
On the proposed five-plane a constant change of basis absorbs $\bar b$
and puts the matrix and a pair of kernel columns in the form
\[
 P=[\,C\mid t\one_2\,],\qquad
 L=\begin{pmatrix}t\one_2\\-C\end{pmatrix},\qquad PL=0,
\]
where $C$ ranges over all $2\times2$ matrices. For a linear solution
$(u,v)$ of $Cu+tv=0$, setting $t=0$ gives $u(C,0)=0$ for invertible
$C$ and hence for all $C$. Thus $u=ta$ and $v=-Ca$ for a constant
two-vector $a$. Write $L_1,L_2$ for the columns. For $t\ne0$ the forms
$D$ and $L_1\wedge L_2$ span the same line and both have first
Pl\"ucker coordinate $t^2$ in the chosen volume normalization. Hence
\[
 D=L_1\wedge L_2=L J L^{\mathsf T},\qquad
 J=\begin{pmatrix}0&1\\-1&0\end{pmatrix}
\]
everywhere by polynomiality. In a matter basis with pairing $J$,
$M=\kappa(J\otimes D)$ for a nonzero constant $\kappa$. Take
$N=\one_2\otimes L$ and $\Omega^{-1}=-\kappa J\otimes J$.
This symmetric invertible pairing gives~\eqref{F1}. The columns have generic
rank four, so the criterion of Section~\ref{closure} applies.

\smallskip
\noindent\emph{Excluding a sixth generator.}
We consider the two rows $(x,y)$ of $P$ as vectors in $S=\C^4$. On any admissible plane of dimension at least five every nonzero row combination must have a proper image in $S$. Indeed if some combination were surjective, we could take it as the first row and restrict to a five-plane on which it is still surjective. There we can write
\[
 (x,y)=(x,Tx+tz),\qquad x\in S,\quad t\in\C,\quad z\ne0 .
\]
For each coupling $n=Ax+tb$ in either sector the coefficient of $t$ in $x^{\mathsf T}n=0$ gives $b=0$. Thus every coupling loses the fifth parameter. The antifield term, however, retains it since $x\wedge y$ contains $t\,x\wedge z$. This dependence cannot be reproduced by any constant pairing.

Now suppose $\dim W=6$. The two row images have dimension at most three, so $W=X\oplus Y$ for hyperplanes $X,Y\subset S$. Since $x+y$ also has a proper image, we have $X=Y$. For $n=Ax+By$ the mixed terms in $x^{\mathsf T}n=y^{\mathsf T}n=0$ place both images in the annihilator $X^\circ$. This gives at most one direction per sector, i.e.\ at most two of the four directions required by $M$ at independent $x,y$. Therefore every six-plane is excluded and hence also every larger space.
\end{proof}

\paragraph{Relation to twisted matter.}
Let us take $\bar b$ to be the invariant antisymmetric identification and twist by the diagonal of $SU(2)_R$ and the dotted spin group. The fifth generator becomes a scalar $Q$ and the four chiral ones form a vector $Q_\mu$. Up to normalization we have
\[
 Q^2=0,\qquad \{Q,Q_\mu\}=P_\mu,\qquad\{Q_\mu,Q_\nu\}=0 .
\]
The auxiliary pairs transform as dotted spinors, as in twisted matter~\cite{LabastidaMarino1995}. It should be noted that this particular five-plane is not preserved by Lorentzian conjugation.

Scalar and vector transformations on twisted matter with auxiliary spinors can be found in~\cite[Eqs.~(14)--(18)]{Geyer}. Setting the mass parameters to zero removes the central terms, and the free matter limit gives the algebra above up to phases and an exchange of chiralities. We compare only the algebra here, as the twisted statistics and the choice of auxiliary variables in~\cite{Geyer} require a separate dictionary. In the following we wish to understand how this choice sits among all linear subspaces of the untwisted complex supersymmetry algebra.

\subsection{Classification of the five-planes}\label{classification}
The construction above used four chiral generators and we may ask if this choice is forced. It is useful to first forget about the splitting $S=S_L\oplus S_R$ into Weyl spinors, as both $Pn=0$ and the complementary-minor formula make sense on the four-dimensional space $S$ alone.

\commentO{Review: the vectors $p,q\in S$ here clash with the scalars $q$ and with the derivative matrix $p$ of App.~B.2--B.4; App.~C.2 uses both $p$'s and both $q$'s within a few lines. Rename the vectors (e.g.\ $e,f$)?}
It turns out that a complex five-plane $W\subset S\oplus S$ admits a compatible factorization if and only if there are a two-plane $\Pi\subset S$ and vectors $p,q$ projecting to a basis of $S/\Pi$ such that
\begin{equation}\label{normal}
 W=(\Pi\oplus \Pi)+\C(p,q).
\end{equation}
Equivalently, every nonzero row combination has an image of dimension three and these images together span $S$. The plane $\Pi$ is intrinsic. The derivation can be found in Appendix~\ref{app:normal}. It relies on the bound on the rank of every row combination, which leaves only two cases. The images of two generic rows either coincide or they are distinct. In the first case there are not enough auxiliary directions. In the second case $\Pi$ is the intersection of the two images. In a basis adapted to~\eqref{normal} the matrix $P$ takes the form $[C\mid t\one_2]$ used in the proof of Proposition~\ref{prop:five}, so the same couplings work for all of these planes.

\paragraph{Orbits of the four-dimensional symmetry group.}
General changes of the spinor basis preserve the factorization problem up to scale. They can mix chiralities, however, so this single normal form need not describe a single orbit of the four-dimensional symmetry group. We consider the connected complexified Lorentz group, $SL(2)_R$ acting on the rows and the complexified $U(1)_r$ acting with opposite weights on the two chiralities. The orbits are then labeled by
\[
 (d_L,d_R)=(\dim(\Pi\cap S_L),\dim(\Pi\cap S_R)).
\]
Indeed row transformations act transitively on ordered quotient bases up to an overall scale over $\C$. On $\Pi$ we may use independent changes of basis in the two Weyl factors, since their common scalar acts trivially on subspaces and their relative scalar is supplied by $U(1)_r^\C$. We split off the two intersections. The remaining part of $\Pi$ is the graph of an isomorphism between subspaces of the two quotients, which can be put in the identity form. For bases $l_i,r_i$ this gives
\begin{center}
\begin{tabular}{clcl}\toprule
$(d_L,d_R)$&Basis of $\Pi$&$(d_L,d_R)$&Basis of $\Pi$\\\midrule
$(2,0)$&$l_1,l_2$&$(0,2)$&$r_1,r_2$\\
$(1,0)$&$l_1,l_2+r_1$&$(0,1)$&$r_1,r_2+l_1$\\
$(1,1)$&$l_1,r_1$&$(0,0)$&$l_1+r_1,l_2+r_2$\\\bottomrule
\end{tabular}
\end{center}
Note that this count keeps the two chiralities distinct and that it uses the relative rescaling.

Up to an exchange of chiralities the scalar--vector realization is the only type containing four mutually anticommuting generators. Indeed the span of four such generators is a linear four-plane in the square-zero locus $C^{\mathsf T}J\bar C=0$. By irreducibility it has to lie in one of the three closed components described in Section~\ref{single}. The two chiral components are themselves four-planes. If $W$ contains one of them, then $\Pi$ is the corresponding Weyl summand, as we can see by projecting onto each row. On the third component the two rows are dependent. In~\eqref{normal} this forces the coefficient of $(p,q)$ to vanish. Dependent pairs in $\Pi\oplus \Pi$ form a proper determinantal hypersurface of dimension three, which is too small to contain the proposed four-plane. Conversely, either Weyl summand supplies four anticommuting generators.

\subsection{Five real supercharges in Lorentz signature}\label{real}
The four chiral generators used above do not by themselves form a real Lorentzian space, so it is a priori not clear if the bound of five is still attainable with real fields. It turns out that it is and that there are two ways to do so. In the first one a distinguished four-dimensional subspace squares along a light ray, while in the second one it squares along a time direction.

\paragraph{The real structure.}
We use the ordered basis $(l_1,l_2,r_1,r_2)$ of $S$ and write $R=-J$ and
\[
 H=\begin{pmatrix}0&-\one_2\\\one_2&0\end{pmatrix},\qquad
 jx=H\overline{x}.
\]
Thus $j^2=-1$ and $j$ exchanges the two Weyl summands. In this subsection and in Appendix~\ref{app:real} an overline denotes complex conjugation of coefficients. With both $R$-symmetry indices upstairs the real ghost condition is
\[
 (x,y)=(x,jx),\qquad PH=R\overline P .
\]
Indeed if $x=(a,b)$ then $y=(-\overline b,\overline a)$ and the translation matrix is $a\overline a^{\mathsf T}+\overline b b^{\mathsf T}$. It is Hermitian and has a positive trace for every nonzero real ghost. Both the row and the spinor structure are quaternionic and the two minus signs make their product a real structure.

\paragraph{The two real types.}
Every real completion can be complexified, so Proposition~\ref{prop:five} bounds the real dimension by five as well. For a real five-plane the intrinsic plane $\Pi$ in~\eqref{normal} has to be $j$-stable, hence $d_L=d_R$. This leaves us only with the complex types $(1,1)$ and $(0,0)$. Conversely, for any $j$-stable $\Pi$ we choose $k\ne0$ in $\Pi$ and $p$ outside of it. Then
\[
 W_{\R}=\{(x,jx): x=a k+b\,jk+t p,\quad a,b\in\C,\quad t\in\R\}
\]
is a real five-plane, and its complexification is~\eqref{normal} with $q=jp$. Every real five-plane with the required factorization is of this form, and each of the two types gives one orbit under the connected Lorentz spin group, $SU(2)_R$ and $U(1)_r$. We can choose the representatives as follows
\begin{center}
\begin{tabular}{cccc}\toprule
Type & $k$ & $p$ & translation at $t=0$, divided by $|a|^2+|b|^2$\\\midrule
$(1,1)$ & $l_1$ & $l_2$ & $\partial_0+\partial_3$\\
$(0,0)$ & $(l_1+r_2)/\sqrt2$ & $(l_1-r_2)/\sqrt2$ & $\partial_0$\\\bottomrule
\end{tabular}
\end{center}
where the last column follows by substituting $x$ in the Hermitian translation matrix above, using $\partial=\partial_0\one+\partial_i\sigma_i$.

For the massless component action of Appendix~\ref{hyperapp} both types close with four real bosonic auxiliary components. Their quadratic form is $|F^1|^2+|F^2|^2$, which is positive in the convention of that appendix. We work out the orbits and the explicit real couplings in Appendix~\ref{app:real}.

\paragraph{The timelike multiplet.}
To be more concrete let us write the $(0,0)$ type explicitly. We parametrize the plane by five real ghosts $\gamma^i$, $\gamma^4$ and $t$ with $i=1,2,3$, where $a=\gamma^3+\im\gamma^4$ and $b=-\gamma^1+\im\gamma^2$. We denote the corresponding supercharges by $Q_i$, $Q_4$ and $Q_5$. Substituting in the translation matrix we obtain the algebra
\begin{equation}\label{fivealgebra}
 \{Q_i,Q_j\}=2\delta_{ij}P_0,\qquad
 \{Q_4,Q_4\}=\{Q_5,Q_5\}=2P_0,\qquad
 \{Q_5,Q_i\}=2P_i,
\end{equation}
where all the other brackets vanish. All five supercharges square to the Hamiltonian, and the momenta appear only in the brackets of $Q_5$ with $Q_i$. The plane is preserved by the diagonal $SU(2)$ of spatial rotations and $SU(2)_R$. Under this group the eight real supercharges decompose into two singlets and two triplets, and we see that the off-shell multiplet keeps both singlets and one of the triplets.

The fields can be organized accordingly. The scalars $q$, the auxiliary field $F$ and two linear combinations $\lambda,\eta$ of the fermions (see Appendix~\ref{app:real}) are all complex doublets of the diagonal $SU(2)$. With $\mathcal A=\gamma^i\sigma_i+\im\gamma^4$ and $\sigma\cdot\partial=\sigma_i\partial_i$ the transformations read
\begin{equation}\label{fiverules}
\begin{aligned}
 \widehat\delta q&=\mathcal A\lambda+t\eta,\\
 \widehat\delta\lambda&=\mathcal A^\dagger\partial_0q+t\,\sigma\cdot\partial q+tF,\\
 \widehat\delta\eta&=t\,\partial_0q+\sigma\cdot\partial\,\mathcal A^\dagger q-\mathcal AF,\\
 \widehat\delta F&=t(\partial_0\lambda-\sigma\cdot\partial\eta)
 -\mathcal A^\dagger(\partial_0\eta-\sigma\cdot\partial\lambda).
\end{aligned}
\end{equation}
They leave invariant the action
\[
 \int d^4x\,\big[|\partial_0q|^2-|\partial_iq|^2
 -\lambda^\dagger(\partial_0\lambda-\sigma\cdot\partial\eta)
 -\eta^\dagger(\partial_0\eta-\sigma\cdot\partial\lambda)+|F|^2\big],
\]
where we use the real Grassmann convention of Appendix~\ref{hyperapp}. The closure can be checked directly. Using $\mathcal A\mathcal A^\dagger=\gamma^i\gamma^i+(\gamma^4)^2$ and $\mathcal A\,\sigma\cdot\partial+\sigma\cdot\partial\,\mathcal A^\dagger=2\gamma^i\partial_i$ we get
\[
 \widehat\delta^2=\big(\gamma^i\gamma^i+(\gamma^4)^2+t^2\big)\partial_0+2t\gamma^i\partial_i
\]
on all the fields without using the equations of motion. Indeed the two brackets in $\widehat\delta F$ are precisely the fermion equations.

In the $(1,1)$ type the four supercharges at $t=0$ square to $P_0+P_3$ instead, while the fifth one squares to $P_0-P_3$. It has nonvanishing brackets with only two of the four, which give the transverse momenta $P_1$ and $P_2$.

Both of these are real subspaces of the ordinary supertranslation algebra. Choosing a particular plane breaks the Lorentz covariance down to its stabilizer. Neither of them contains the usual four real generators of an $\cN=1$ algebra, since the complexification would contradict the extension test above.

\paragraph{Larger multiplets and central charges.}
The restriction on the added fields matters even at zero central charge. For example, the conformal hyperplet of~\cite{Faux} uses a larger multiplet with additional fermionic and gauge degrees of freedom. Our bound concerns only the addition of auxiliary fields to the given fermion variations and as such it says nothing about these enlarged representations.

The Fayet--Sohnius construction~\cite{Fayet1976,Sohnius1978} includes a central charge (for a twisted superspace treatment see~\cite{Kato}). The same-chirality determinants in $D$ are precisely the bilinears allowed in the differentials of central ghosts. Such an extension changes the closure equation~\cite{Brandt1998} and therefore our maximality statement does not apply to it.

\section{Ten-dimensional super Yang--Mills theory}\label{sym}
\subsection{The quadratic term and its image}
We now turn to ten-dimensional super Yang--Mills theory. Let $\Gamma^m_{\alpha\beta}$ and $\widetilde\Gamma^{m\,\alpha\beta}$ be the symmetric $16\times16$ blocks of the ten-dimensional gamma matrices. The first one acts on spinors of the chirality of $\gamma$ and $\lambda$ and the second one on spinors of the opposite chirality. They satisfy
\[
 \Gamma^m\widetilde\Gamma^n+\Gamma^n\widetilde\Gamma^m=2\eta^{mn},
\]
and their explicit form is given in Appendix~\ref{app:conventions}. The supersymmetry variation of the connection is proportional to $\gamma\Gamma_m\lambda$. A new term $nG$ in the gaugino variation therefore requires $\gamma\Gamma_m n=0$ for every $m$. Let $w^m=\gamma\Gamma^m\gamma$ denote the unscaled bilinear. In the normalization of~\cite{AKLL2007} the relevant matrix is
\begin{equation}\label{ten}
 K=\tfrac12 w_m\widetilde\Gamma^m-\gamma\gamma^{\mathsf T}.
\end{equation}
Here $K$ denotes the matrix which we wish to write as a positive sum of squares on the real slice.
With the kinetic sign of Appendix~\ref{ymapp}, $M=-K$ and $\Omega=\one$ in~\eqref{F1}. The Fierz identity $w_m\Gamma^m\gamma=0$ implies $(\gamma\Gamma_m)K=0$.

We choose a time direction as in Appendix~\ref{app:conventions} and define $h=\gamma^{\mathsf T}\gamma$, $u_i=\gamma^{\mathsf T}\Gamma_i\gamma$ and $A=[\Gamma_1\gamma\ \cdots\ \Gamma_9\gamma]$. The nine spatial Clifford matrices are symmetric and their anticommutators give $A^{\mathsf T}A=h\one_9$. Differentiating the Fierz identity $u_i\Gamma_i\gamma=h\gamma$ with respect to the commuting spinor we obtain
\[
 2AA^{\mathsf T}+u_i\Gamma_i=2\gamma\gamma^{\mathsf T}+h\one_{16},
 \qquad\boxed{K=h\one_{16}-AA^{\mathsf T}} .
\]
We see that for every nonzero real ghost $K/h$ is the orthogonal projector onto the seven directions complementary to the nine spatial variations. The time component adds no further constraint since $Au=h\gamma$.

\subsection{Upper bounds}
\paragraph{The upper bound of nine supercharges.}
Suppose that $K=N\Omega^{-1}N^{\mathsf T}$ on a real $\nu$-plane with seven linear columns. For a minimal real factorization the pairing is necessarily positive definite by the inertia of $K$, so we may take $\Omega=\one$ and $K=NN^{\mathsf T}$. Then
\[
 U=[A\mid N],\qquad UU^{\mathsf T}=h\one_{16},
\]
so that $(\gamma,z)\mapsto U(\gamma)z$ is an orthogonal multiplication. Equation~\eqref{HR} then gives $\nu\leq\rho_{\rm HR}(16)=9$. In the case of the particle only one column was prescribed. Here nine columns are fixed, so attaining the bound requires a separate construction. The reduction to one dimension gives the same count from nine spatial fields and seven auxiliaries paired with sixteen fermions~\cite{GatesRana1995,PashnevToppan,KRT2005}.

\paragraph{No factorization for all sixteen supercharges.}
On the full spinor space we write an admissible column as $B\gamma$. The temporal constraint makes $B$ skew, and the spatial equations then require $[B,\Gamma_i]=0$ for all $i$. The real irreducible Clifford module has a scalar commutant, so $B=0$. Note that this argument holds for any number of proposed columns. The variable auxiliary spaces of~\cite{AKLL2007} avoid the assumption of linearity.

\subsection{Nine real supercharges}
We choose a null line $\ell$ and define $U_\ell=\ker(\ell_m\Gamma^m)$. In light-cone coordinates the eight generators $(x,0)$ give the octonionic particle problem again. For a ninth generator $(0,1)$ we simply extend $xe_A$ to $(xe_A,te_A)$ at $\gamma=(x,t)$. We give the details in order to see where the choice of the generator enters.
\begin{proposition}[Nine real supercharges]
\label{prop:step6}
Let $\ell$ be real null and $\zeta$ real with $\zeta\notin U_\ell$.
The linear solution space of~\eqref{F2} on $W=(U_\ell)_{\mathbb R}\oplus\R\zeta$ is
seven-dimensional and gives the seven auxiliary fields of the
nine-supercharge formulation. Over $\C$ the construction applies
when the image of the ninth direction in the complementary
light-cone spinor has nonzero quadratic norm.
\end{proposition}

\begin{proof}
We use light-cone coordinates $\gamma =(x,t y)$, with $U_\ell$ the
$x$-summand. The transverse bilinear is given by the eight pairings
$\langle x,L_a y\rangle$, with $L_a$ left multiplication by the
octonion basis elements, including the unit. Rescale $t$ to normalize $y$. By triality the spinor action of
$\mathrm{Spin}(8)$ on this summand covers the special orthogonal
group, which acts transitively on unit vectors. We may therefore take
$y=1$, transforming the other two triality factors simultaneously. At $t=0$ and
non-isotropic $x$, the kernel of $\gamma\Gamma^m$ is $x^\perp$ in
the $x$-summand. A ghost-linear coupling must therefore have the
form $(Ax+t f,t b)$ with $A$ skew. The light-cone equations
give $f=0$ and $\langle y,b\rangle=0$. The transverse equations are
\begin{equation}
 \langle Ax,L_a y\rangle+\langle x,L_a b\rangle=0
 \qquad (a=0,\ldots,7).
 \label{eq:triality-linear}
\end{equation}
For $y=1$ they give $Ax=xb$ with $b$ imaginary. For orthonormal
imaginary $b_A$, put $N_A=(xb_A,t b_A)$. Then
\begin{equation}
 \gamma\Gamma^mN_A=0,\qquad
 N_A\Gamma^mN_B=\delta_{AB}w^m,\qquad
 K=\sum_A N_A N_A^{\mathsf T}.
 \label{eq:step6}
\end{equation}
To check these identities, let $L_x$ denote left multiplication by
$x$, and let $e$ be the octonion unit. The relation
$A L_a e=L_a b$ fixes $A$ on a basis, and right multiplication by
imaginary $b$ is skew by the norm identity. For any octonion $u$ put
$B(u)=(xu,tu)$. The light-cone bilinears of $B(u)$ are those of
$\gamma $ times $|u|^2$. The transverse ones obey the same rule since
\[
 \langle xu,e_a u\rangle=|u|^2\langle x,e_a\rangle
\]
by polarization of norm multiplicativity. Polarizing in $u$ and
taking the orthonormal basis $e,b_1,\ldots,b_7$ proves both bilinear
identities. For completeness, substitution of the gamma matrices of
Appendix~\ref{app:conventions} gives
\[
 \tfrac12 w_m\widetilde\Gamma^m
 =\begin{pmatrix}|x|^2\one_8&tL_x\\tL_x^{\mathsf T}&t^2\one_8\end{pmatrix}
 =BB^{\mathsf T}.
\]
Subtracting $B(e)B(e)^{\mathsf T}=\gamma\gamma^{\mathsf T}$ leaves precisely
the seven required summands. These are polynomial identities with the
bilinear norm, so they persist over $\C$.
\end{proof}

\paragraph{The interacting theory.}
The extension to the interacting theory is fairly straightforward. We take the seven auxiliary fields $G^A$, $A=1,\dots,7$, to be adjoint-valued. The completeness relation cancels the covariant gaugino equation in the square, and $\gamma\Gamma_m N_A=0$ removes the extra term on the connection. The field-dependent gauge parameter uses only the connection, so the gauge ghost acquires no extra variation. The mixed terms cancel by equivariance. The argument of Section~\ref{closure} then gives the closure on $G$, and we do not have to calculate the variation of the connection inside the Dirac operator separately. In this way we recover the interacting construction of~\cite{Berkovits1993,Evans1994a,BBBM2007}.

\subsection{A null ninth direction}
For the complex null direction $y=1+\im e_1$ seven solutions survive but they cannot furnish seven auxiliary fields. To see this we write~\eqref{eq:triality-linear} as $A(ay)=ab$ for every complex octonion $a$. The image $E$ and the kernel $E'$ of right multiplication by $y$ are complementary isotropic four-planes, since they are the two eigenspaces of the skew complex structure given by right multiplication by $e_1$.

For $a\in E'$ we have $ab=0$, which forces $b=\beta y$. Indeed the Clifford matrices
$\left(\begin{smallmatrix}0&L_a\\L_a^{\mathsf T}&0\end{smallmatrix}\right)$
annihilate both $(0,y)$ and $(0,b)$ for all such $a$, and their common kernel is a line. To show this we choose four annihilators from a basis of $E'$ and dual creators from $E$, normalized to have the mixed anticommutator $\delta_{ij}$. The sixteen ordered subset products of creators on $(0,y)$ are independent, as applying the annihilators of a longest term in any relation isolates its coefficient. They exhaust the spinor space, and only the empty product survives all four kernel conditions.

Thus $A|_E=\beta\one$, and conversely this is sufficient. In dual bases of $E\oplus E'$ we obtain
\[
 A=\begin{pmatrix}\beta\one&B\\0&-\beta\one\end{pmatrix},
 \qquad B^{\mathsf T}=-B ,
\]
which gives $1+6$ parameters. Let us write $1=u+v$ in this splitting. Both components are nonzero since the unit has norm one. At $\gamma=(1,0)$ we get $A1=\beta(u-v)+Bv$. The values $Bv$ fill the three-plane $E\cap v^\perp$ and the first term adds one more direction. The evaluation rank is therefore four, whereas $K$ has rank seven. This precludes~\eqref{F1} even with redundant columns.

\section{Auxiliary fields for a single supercharge}\label{single}
In localization we often need closure for one generator only~\cite[Sec.~2]{Pestun}. BV localization can also work directly with on-shell multiplets~\cite{LosevLysov,BKK}. In this section we study what is needed in order to retain an ordinary off-shell differential. We take $\gamma=tQ$. When $[Q,Q]=0$, we may set the translation ghosts to zero and keep $t$ as a commuting variable of degree one. The restricted action is $S_{\rm BV}^{\rm gauge}+tI_1(Q)+t^2I_2(Q)$, where for nongauge theories the first term is the classical action. Specializing to $t=1$ requires passing to parity or regrading by a compatible $R$-symmetry~\cite{ESW2018,ElSW2020}. The fermion block becomes $M(Q)$.

Over $\C$ we choose a basis $n$ of its image. By symmetry we have $M(Q)=-n\Omega^{-1}n^{\mathsf T}$ with $\Omega$ invertible on this basis. Then $N(tQ)=tn$ and $\Omega$ solve~\eqref{F1}. Where the master equation gives compatibility, the argument of Section~\ref{closure} shows that $\rank M(Q)$ auxiliaries suffice. This is also the lower bound. Gauge ghosts have to be checked separately. It should be noted that neither the basis nor its pairing need extend linearly to a second supercharge.

\subsection{Analytic supercharges}
For the hypermultiplet the vanishing of the complementary minors means $\rank P\leq1$ and thus
\[
 \gamma^{\alpha i}=\lambda^\alpha u^i,\qquad
 \bar\gamma^{\dot\alpha i}=\bar\lambda^{\dot\alpha}u^i .
\]
For fixed $[u]\in\CP^1$ all four projected generators anticommute. These are the analytic directions of harmonic and projective superspace~\cite{GIKOS1984,GIOS,KLR1984,LR1988,Kuzenko2010}. The component calculation recovers their parameter space, whereas a choice of superfields, the dependence on $u$ and an integration prescription are additional data.

On the five-plane of Section~\ref{hyper} the translation vanishes exactly when $tC=0$. The scalar axis has rank four away from zero. On the vector four-plane the rank drops from four to zero at $\det C=0$. We see that the simultaneous completion keeps fields which the individual differentials do not need.

\subsection{Scalar--tensor duality}\label{duality}
Let us dualize one free scalar locally by $d\varphi=\star dB$. The resulting tensor multiplet has a triplet $L^{ij}$ and a two-form. Its auxiliary columns are proportional to $n^i{}_\alpha=\epsilon_{\alpha\beta}\gamma^{\beta i}$ and $\widetilde n^i{}_{\dot\alpha}=\epsilon_{\dot\alpha\dot\beta}\bar\gamma^{\dot\beta i}$. In the scalar variation they produce $\gamma^{\alpha(i}n^{j)}{}_\alpha=0$ and on the two-form $J_{ij}n^i{}_{(\alpha}n^j{}_{\beta)}=0$. Pairing the columns off diagonally gives a product which vanishes on either pure chirality.

The four-dimensional square-zero equation $C^{\mathsf T}J\bar C=0$ gives three components. If both blocks are nonzero, they have to be of rank one with the same $R$-symmetry line. The fermionic ranks are
\begin{center}
\begin{tabular}{lcc}\toprule
Generic point & Hyper & Tensor\\\midrule
Chiral or antichiral &4&0\\
Analytic with both chiralities &0&2\\
Intersections &0&0\\\bottomrule
\end{tabular}
\end{center}
We observe that the two descriptions exchange the components on which the quadratic term vanishes. For the free tensor the same count works on the full local complex. The square on the two-form contains a gauge transformation with parameter $W$, which we absorb in the variation of the one-form ghost $\xi$. The remaining gradient is absorbed by the scalar ghost-for-ghost $\sigma$. In the notation of Appendix~\ref{tensorapp} we have
\[
 bB=rB+d_1\xi,\qquad b\xi_{\alpha\dot\alpha}=-W_{\alpha\dot\alpha}+\partial_{\alpha\dot\alpha}\sigma,\qquad b\sigma=\mathcal V^{\alpha\dot\alpha}\xi_{\alpha\dot\alpha},
\]
where $b$ omits the translation ghost and squares to translation at each stage. Neither of the ghosts requires another auxiliary field.

\subsection{Pure spinors and reduction to four dimensions}\label{pure}
For complex ten-dimensional ghosts $w=0$ is the pure spinor equation, which is the starting point of the pure spinor superfield formalism~\cite{Nilsson1986,Howe1991a,Howe1991b,Berkovits2000,MovshevSchwarz,Cederwall2013,EHSW2021}. At a nonzero solution~\eqref{ten} becomes $-\gamma\gamma^{\mathsf T}$. The ghost itself is an admissible column, since compatibility is precisely $w=0$. Conversely, if $w\ne0$ we can choose a time direction with $h\ne0$ by a complex Lorentz transformation. The nine covectors $\gamma\Gamma_i$ are then independent since their Gram matrix is $h\one$, and the temporal one follows from the Fierz identity. The projector calculation is algebraic, with the bilinear transpose used throughout, and gives rank seven. Thus a single direction suffices exactly on the nonzero pure cone.

\paragraph{Reduction to four dimensions.}\label{reduction}
We now reduce $A_m$ to a connection $A_\mu$ and six scalars $X_I$. The four-dimensional $\cN=4$ supertranslation algebra requires only $w^\mu=0$. The internal bilinear $w^I$, however, still couples to $X_I$ in the gauge-ghost transformation and enters~\eqref{ten}. The fermionic rank is one precisely for a nonzero pure lift and seven otherwise.

Let us write the two ghost blocks as maps with rows in $\C^4$ and its dual. Their row spaces annihilate each other. The internal bilinear is the sum, with a convention-dependent relative sign, of their two exterior minors identified by the volume form. Hence it vanishes for ranks $(1,0),(1,1)$ and is nonzero for $(2,0),(2,1)$, including the exchanged cases. At $(2,2)$ the minors are proportional, so the cancellation is one additional condition on their relative scale. Therefore the two ranks alone do not determine the number of auxiliary fields.

\subsection{Twisted theories}
For the Donaldson--Witten choice~\cite{Witten1988,BaulieuSinger1988} the vector triplet becomes a self-dual two-form, and the hypermultiplet auxiliaries form the spinor pair of twisted matter~\cite{LabastidaMarino1995}. In $\cN=4$ theories it matters which representative we choose within a family of twists~\cite{VafaWitten1994,KapustinWitten2006,ElSW2020}. Here we just summarize the counts before any further BV reduction, where the gauge entries are per Lie algebra component.
\commentO{Suggestion: the hyper/tensor rows point to Sec.~7.2, whose table speaks of (anti)chiral and analytic points, not Donaldson--Witten. Add half a sentence that the DW scalar is antichiral (Sec.~5.2, twisted matter), so the reader can match the rows.}
\begin{center}\small
\begin{tabular}{llrl}\toprule
Multiplet & Choice of nonzero complex supercharge & Rank & Derived in\\\midrule
$4d$ chiral & Holomorphic &0 & Section~\ref{familiar}\\
$4d$ vector, $\cN=1$ & Holomorphic &1 & Section~\ref{familiar}\\
$4d$ vector, $\cN=2$ & Donaldson--Witten &3 & Appendix~\ref{lowervector}\\
$4d$ hypermultiplet & Donaldson--Witten &4 & Section~\ref{duality}\\
$4d$ tensor multiplet & Donaldson--Witten &0 & Section~\ref{duality}\\
$10d$ super Yang--Mills & Pure spinor &1 & Section~\ref{pure}\\
$4d$ vector, $\cN=4$ & Pure lift / no pure lift &1 / 7 & Section~\ref{reduction}\\\bottomrule
\end{tabular}
\end{center}

\section{Discussion and outlook}
In this paper we have studied how to recover auxiliary fields from the BV master action. Once an auxiliary field is eliminated, its transformation law is no longer visible. The BV action, however, retains the product of its couplings contracted with the inverse auxiliary quadratic form. At a single supercharge this product tells us how many independent directions are involved. At a sum of supercharges it also tells us how the couplings for different generators have to pair. The simultaneous reconstruction is restrictive precisely due to these mixed terms.

Once we have found compatible couplings, the auxiliary transformations in our ansatz are fixed by invariance. When the coupling map is generically injective, the closure on the original fields already implies the closure on the auxiliaries. Indeed a failure of closure would otherwise appear once we apply the differential a third time to the original fields.

This explains why the answer for the hypermultiplet depends on the supercharges we start with. The usual $\cN=1$ choice is maximal under inclusion and its four generators cannot be extended even if we allow for more auxiliary fields. The maximal dimension is nevertheless five. Among the six complex orbits attaining it, the requirement of four mutually anticommuting generators picks out the scalar--vector construction up to an exchange of chiralities.
\commentO{Suggestion: the discussion never mentions the real Lorentzian result, although the timelike multiplet~\eqref{fiverules} is the most concrete new output. One or two sentences here (null vs timelike type, four real auxiliaries)?}

In the ten-dimensional example it is useful to compare with the bundle construction of~\cite{AKLL2007}, where the fiber can follow the ghost. Here a single auxiliary field has to have a prescribed variation for every linear combination of the chosen generators. The null example shows where this requirement enters. Namely, the evaluation can lose rank at a ghost where the quadratic antifield term still has its full generic rank. The missing directions cannot be recovered by any change of the auxiliary pairing.

The particle and the gaugino lead to the same orthogonal completion problem with different prescribed columns. This explains the real bound of nine without reducing the dynamics. However, the argument has its limits. Complex isotropic directions require a separate treatment, and neither the bound nor the factorization criterion classifies extensions by arbitrary new multiplets, derivative couplings or higher antifield terms.

Finally, the counts obtained here belong to each choice of component fields separately, and scalar--tensor duality shows that they can differ between two dual descriptions. It would be interesting to keep the independent one-form and its two-form Lagrange multiplier in a first-order \emph{parent action} and follow the antifield sources through the two reductions. In this way, we could identify which changes in the rank come from eliminating fields and which require a change of symmetry representatives. It is, however, unclear at the moment if a single choice of auxiliary couplings in the parent theory can account for both columns of the rank table after reduction.
\section*{Acknowledgments}
\addcontentsline{toc}{section}{Acknowledgments}
The work of OH is supported by the Czech Science Foundation GA\v{C}R
through the grant ``On- and Off-shell Superspace Representations''
(GA26-23375S), and funded by the Deutsche Forschungsgemeinschaft
(DFG, German Research Foundation) -- Project number 517493862. P.A.G. thanks L. Castellani and the Theoretical Physics Group in Politecnico in Turin for useful discussions on auxiliary fields. 

\appendix

\section{Conventions}
\label{app:conventions}

Antifields have opposite parity and ghost number $-1-\mathrm{gh}(\Phi)$. We use left Euler derivatives and put the antifield first in the source pairing. More explicitly, $s=(S,\cdot)$ with $(\Phi^I,\Phi^*_J)=(-1)^{|\Phi^I|}\delta^I_J$, extended by odd graded antisymmetry and the graded Leibniz rule. For even $S$ this gives
\[
 s\Phi^I=\frac{\delta_l S}{\delta\Phi^*_I},\qquad
 s\Phi_I^*=\frac{\delta_l S}{\delta\Phi^I}.
\]
Variations stand on the left in the definition of these Euler derivatives. All identities between local functionals are modulo total derivatives with boundary terms suppressed. The transpose of an algebraic coupling is ordinary transpose, whereas a formal transpose of differential operators includes integration by parts. Bars denote independent variables after complexification. We absorb common phases of kinetic operators into the spinor conventions. For the $R$-symmetry contraction we use $J_{12}=1$. Write $\mathcal V^{\alpha\dot\alpha}=J_{ij}\gamma^{\alpha i}\bar\gamma^{\dot\alpha j}$ for the mixed translation bilinear in the hypermultiplet.

Repeated indices are summed. In three and four dimensions
the spinor indices take two values, with
\(\epsilon^{12}=1=-\epsilon_{12}\) and the analogous dotted
convention. Thus \(\gamma_\alpha=\epsilon_{\alpha\beta}\gamma^\beta\)
and \(\psi^\alpha=\epsilon^{\alpha\beta}\psi_\beta\).
The supersymmetry ghost \(\gamma\) is even and constant, and the
translation ghost \(c\) is odd and constant. We write
\(v^{\alpha\beta}\), \(v^{\alpha\dot\alpha}\), or \(v^m\) for the
translation bilinear in the relevant basis. In a bispinor basis the
translation ghost has the same index type as \(v\), and its antifield
carries the dual indices. The constant ghost source is outside the
spacetime integral. In each section the constant ghost variations
are \(s\gamma=0\) and \(sc=-v\) in the indicated basis, with
\(s\bar\gamma=0\) in four dimensions.

\paragraph{Ten dimensions.} $\Gamma^m_{\alpha\beta}$ and $\widetilde\Gamma^{m\,\alpha\beta}$ are
symmetric $16\times16$ matrices with $\Gamma^m\widetilde\Gamma^n+\Gamma^n\widetilde\Gamma^m=
2\eta^{mn}$, $\eta=\mathrm{diag}(-1,1,\dots,1)$, and
$K^{\alpha\beta}=\tfrac12w_m\widetilde\Gamma^{m\,\alpha\beta}-\gamma^\alpha\gamma^\beta$. In the explicit
basis used for the computations,
\begin{equation}
\Gamma^0=-\widetilde\Gamma^0=\one ,
\qquad
\Gamma^i=\widetilde\Gamma^i=\begin{pmatrix}0&L_i\\ L_i^{\mathsf T}&0\end{pmatrix}\ (i=1,\dots,8),
\qquad
\Gamma^9=\widetilde\Gamma^9=\begin{pmatrix}\one_8&0\\0&-\one_8\end{pmatrix},
\end{equation}
where $L_a$, $a=1,\dots,7$, is left multiplication by the imaginary octonion unit $e_a$ on
$\OO\cong\R^8$, with $e_ie_j=e_k$ for $(ijk)$ a cyclic permutation of one of $(124)$, $(235)$,
$(346)$, $(457)$, $(561)$, $(672)$, $(713)$, and $L_8=\one_8$ (written $L_0$ in the proof of
Proposition~\ref{prop:step6}). The Fierz identity
$\Gamma_{m(\alpha\beta}\Gamma^m_{\rho)\delta}=0$ holds, $w$ is null and
$(\gamma\Gamma^m)_\beta K^{\beta\rho}=0$. For $\ell^m=(1,0,\dots,0,1)$ the space $U_\ell$ of
Proposition~\ref{prop:step6} is the $\Gamma^9=+1$ eigenspace, i.e.\ the first summand used in its
proof.

\section{Component BV actions}\label{actions}
To display all source terms without repeating translations define
\[
 \mathcal T=\sum_{Z} Z^* c^m\partial_m Z,\qquad
 S=S_0+\int(\mathcal R+\mathcal B+\mathcal T)-c_m^*v^m.
\]
The sum runs over the local generators, including local ghosts. The constant ghost term lies outside the spacetime integral. We write $r_0$ and $r$ for the rigid supersymmetry variations $\delta_\gamma$ and $\widehat\delta$ of Section~\ref{method}, before and after adding the auxiliary fields, and $b_0$, $b$ when gauge transformations are included. Here $\mathcal R$ collects the remaining linear sources and $\mathcal B$ the fermionic quadratic density. A trace is understood for adjoint fields. We give representative phase conventions for the sources. The tensor entry includes both stages of the gauge symmetry.

\subsection{Three-dimensional scalar multiplet}\label{scalarapp}

For the real scalar \(\varphi\) and the two-component fermion
\(\psi_\alpha\), use the symmetric derivative \(\partial_{\alpha\beta}\) and set
\begin{align*}
 \partial^{\alpha\beta}
   &=\epsilon^{\alpha\rho}\epsilon^{\beta\sigma}\partial_{\rho\sigma},
 &\partial_\alpha{}^\beta
   &=\partial_{\alpha\rho}\epsilon^{\beta\rho},
 &\Delta_3&=\tfrac12\partial^{\alpha\beta}\partial_{\alpha\beta},
 &v^{\alpha\beta}&=\gamma^\alpha\gamma^\beta .
\end{align*}
The operator \(\Delta_3\) is the determinant of the symmetric
derivative matrix. The classical action and its left Euler
derivatives are
\begin{align*}
 S_0&=\int d^3x\,
  \left[\tfrac14\partial^{\alpha\beta}\varphi\,\partial_{\alpha\beta}\varphi
    +\tfrac12\psi^\alpha\partial_\alpha{}^\beta\psi_\beta\right],\\
 E_\varphi&=-\Delta_3\varphi,
 &E_\psi^\alpha&=-\partial^{\alpha\beta}\psi_\beta .
\end{align*}
The rigid rules before adding the auxiliary are
\[
 r_0\varphi=\gamma^\alpha\psi_\alpha,\qquad
 r_0\psi_\alpha=\gamma^\beta\partial_{\alpha\beta}\varphi .
\]
The three source densities are
\begin{align*}
 \mathcal R&=\varphi^*\gamma^\alpha\psi_\alpha
        +\psi^{*\alpha}\gamma^\beta\partial_{\alpha\beta}\varphi,\\
 \mathcal B&=-\tfrac12
       \psi^{*\alpha}\gamma_\alpha\psi^{*\beta}\gamma_\beta,\\
 \mathcal T&=\varphi^*c^{\alpha\beta}\partial_{\alpha\beta}\varphi
        +\psi^{*\rho}c^{\alpha\beta}\partial_{\alpha\beta}\psi_\rho.
\end{align*}
In particular,
\[
 S_{\rm red}=S_0+\int d^3x\,(\mathcal R+\mathcal B+\mathcal T)
                    -c^*_{\alpha\beta}\gamma^\alpha\gamma^\beta.
\]
Use the dual symmetric pairing for \(c^{\alpha\beta}\) and
\(c^*_{\alpha\beta}\). The rigid square is
\begin{align*}
 r_0^2\varphi&=\gamma^\alpha\gamma^\beta
                      \partial_{\alpha\beta}\varphi,\\
 r_0^2\psi_\alpha&=\gamma^\rho\gamma^\sigma
       \partial_{\rho\sigma}\psi_\alpha+\gamma_\alpha\gamma_\beta E_\psi^\beta .
\end{align*}

Add a real scalar \(F\) with classical density \(\tfrac12F^2\).
The off-shell rules are
\begin{align*}
 r\varphi&=\gamma^\alpha\psi_\alpha,&
 r\psi_\alpha&=\gamma^\beta\partial_{\alpha\beta}\varphi+\gamma_\alpha F,\\
 rF&=-\gamma_\alpha E_\psi^\alpha
      =\gamma^\alpha\partial_{\alpha\beta}\psi^\beta .
\end{align*}
Here \(\gamma^\alpha\gamma_\alpha=0\) preserves the scalar square,
and \(rF\) cancels the fermionic Euler term. The off-shell master action
is obtained by replacing \(\mathcal B\) in \(S_{\rm red}\) by
\[
 \tfrac12 F^2+\psi^{*\alpha}\gamma_\alpha F
    +F^*\bigl(\gamma^\alpha\partial_{\alpha\beta}\psi^\beta
       +c^{\alpha\beta}\partial_{\alpha\beta}F\bigr).
\]
On \(F^*=0\), stationarity gives \(F=-\psi^{*\alpha}\gamma_\alpha\)
and recovers \(\mathcal B\).

\subsection{Four-dimensional chiral matter}\label{chiralapp}

The fields are \(\varphi,\bar\varphi,\psi_\alpha,\bar\psi_{\dot\alpha}\).
Barred fields and ghosts are independent upon complexification.
The spacetime derivative is written as a bispinor. Set
\[
 \partial^{\alpha\dot\alpha}
  =\epsilon^{\alpha\beta}\epsilon^{\dot\alpha\dot\beta}
      \partial_{\beta\dot\beta},\qquad
 \Delta_4=\tfrac12\partial^{\alpha\dot\alpha}\partial_{\alpha\dot\alpha},
 \qquad
 v^{\alpha\dot\alpha}=\gamma^\alpha\bar\gamma^{\dot\alpha}.
\]
The raised derivative is the cofactor with the slots in the order shown,
so \((\operatorname{adj}p)^{\dot\alpha\alpha}=\partial^{\alpha\dot\alpha}\)
and \(\Delta_4=\det p\) for \(p=(\partial_{\alpha\dot\beta})\).
Define \(W'=dW/d\varphi\), \(W''=d^2W/d\varphi^2\), and
\(\bar W'=d\bar W/d\bar\varphi\),
\(\bar W''=d^2\bar W/d\bar\varphi^2\).
With the odd factors ordered explicitly, the classical action is
\begin{align*}
 S_0=\int d^4x\,
 \Bigl[&-\bar\varphi\,\Delta_4\varphi
   -\bar\psi_{\dot\alpha}\partial^{\alpha\dot\alpha}\psi_\alpha
   -W'\bar W'\\
   &-\tfrac12 W''\psi^\alpha\psi_\alpha
    -\tfrac12\bar W''\bar\psi^{\dot\alpha}\bar\psi_{\dot\alpha}\Bigr].
\end{align*}
The rigid rules before adding auxiliaries are
\begin{align*}
 r_0\varphi&=\gamma^\alpha\psi_\alpha,&
 r_0\bar\varphi&=\bar\gamma^{\dot\alpha}\bar\psi_{\dot\alpha},\\
 r_0\psi_\alpha&=\bar\gamma^{\dot\beta}\partial_{\alpha\dot\beta}\varphi
                     -\gamma_\alpha\bar W',&
 r_0\bar\psi_{\dot\alpha}&=\gamma^\beta\partial_{\beta\dot\alpha}\bar\varphi
                     -\bar\gamma_{\dot\alpha}W'.
\end{align*}
The linear and quadratic source densities and local translation
density are
\begin{align*}
 \mathcal R={}&\varphi^*\gamma^\alpha\psi_\alpha
       +\bar\varphi^*\bar\gamma^{\dot\alpha}\bar\psi_{\dot\alpha}\\
 &+\psi^{*\alpha}
      (\bar\gamma^{\dot\beta}\partial_{\alpha\dot\beta}\varphi
             -\gamma_\alpha\bar W')
   +\bar\psi^{*\dot\alpha}
      (\gamma^\beta\partial_{\beta\dot\alpha}\bar\varphi
             -\bar\gamma_{\dot\alpha}W'),\\
 a={}&\psi^{*\alpha}\gamma_\alpha,\qquad
 \bar a=\bar\psi^{*\dot\alpha}\bar\gamma_{\dot\alpha},
 \qquad \mathcal B=-a\bar a,\\
 \mathcal T={}&\varphi^*c^{\beta\dot\beta}\partial_{\beta\dot\beta}\varphi
   +\bar\varphi^*c^{\beta\dot\beta}\partial_{\beta\dot\beta}\bar\varphi\\
 &+\psi^{*\alpha}c^{\beta\dot\beta}\partial_{\beta\dot\beta}\psi_\alpha
   +\bar\psi^{*\dot\alpha}c^{\beta\dot\beta}
                                \partial_{\beta\dot\beta}\bar\psi_{\dot\alpha}.
\end{align*}
Thus
\[
 S_{\rm red}=S_0+\int d^4x\,(\mathcal R+\mathcal B+\mathcal T)
                      -c^*_{\alpha\dot\alpha}\gamma^\alpha\bar\gamma^{\dot\alpha}.
\]
The left fermionic Euler derivatives are
\[
 E_\psi^\alpha=-\partial^{\alpha\dot\beta}\bar\psi_{\dot\beta}
                      +W''\psi^\alpha,\qquad
 E_{\bar\psi}^{\dot\alpha}
        =-\partial^{\beta\dot\alpha}\psi_\beta+\bar W''\bar\psi^{\dot\alpha}.
\]
In the fermion square they enter as
\begin{align*}
 r_0^2\psi_\alpha
 &=v^{\beta\dot\beta}\partial_{\beta\dot\beta}\psi_\alpha
         +\gamma_\alpha\bar\gamma_{\dot\beta}E_{\bar\psi}^{\dot\beta},\\
 r_0^2\bar\psi_{\dot\alpha}
 &=v^{\beta\dot\beta}\partial_{\beta\dot\beta}\bar\psi_{\dot\alpha}
         +\bar\gamma_{\dot\alpha}\gamma_\beta E_\psi^\beta .
\end{align*}

Introduce \(F,\bar F\) with density \(F\bar F\).
Add \(\gamma_\alpha F\) and \(\bar\gamma_{\dot\alpha}\bar F\)
to \(r_0\psi_\alpha\) and \(r_0\bar\psi_{\dot\alpha}\), respectively.
The scalar variations stay as above, and
\begin{align*}
 rF
  &=-\bar\gamma_{\dot\alpha}E_{\bar\psi}^{\dot\alpha}
    =\bar\gamma_{\dot\alpha}\partial^{\beta\dot\alpha}\psi_\beta
                +\bar W''\bar\gamma^{\dot\alpha}\bar\psi_{\dot\alpha},\\
 r\bar F
  &=-\gamma_\alpha E_\psi^\alpha
    =\gamma_\alpha\partial^{\alpha\dot\beta}\bar\psi_{\dot\beta}
                +W''\gamma^\alpha\psi_\alpha .
\end{align*}
The first term in \(rF\) is
\(-\bar\gamma^{\dot\alpha}\epsilon^{\beta\rho}
\partial_{\rho\dot\alpha}\psi_\beta\). The Yukawa terms in the two
variations are \(r\bar W'\) and \(rW'\), respectively. The off-shell
master action replaces \(\mathcal B\) by
\begin{align*}
 F\bar F+aF+\bar a\bar F
   &+F^*\bigl(rF+c^{\beta\dot\beta}\partial_{\beta\dot\beta}F\bigr)
    +\bar F^*\bigl(r\bar F+c^{\beta\dot\beta}
                                \partial_{\beta\dot\beta}\bar F\bigr).
\end{align*}
On \(F^*=\bar F^*=0\), stationarity gives \(F=-\bar a\),
\(\bar F=-a\).

The usual superfield variables are
\(F_{\rm std}=F-\bar W'\) and
\(\bar F_{\rm std}=\bar F-W'\). Their rigid variations contain only
derivatives of the fermions,
\[
 rF_{\rm std}=\bar\gamma_{\dot\alpha}\partial^{\beta\dot\alpha}\psi_\beta,\qquad
 r\bar F_{\rm std}=\gamma_\alpha\partial^{\alpha\dot\beta}\bar\psi_{\dot\beta}.
\]
On the zero auxiliary-antifield slice, the classical potential,
auxiliary density, and auxiliary-dependent fermion sources together
become
\[
 F_{\rm std}\bar F_{\rm std}
       +F_{\rm std}(W'+a)+\bar F_{\rm std}(\bar W'+\bar a).
\]
Eliminating \(F_{\rm std},\bar F_{\rm std}\) yields
\(-(W'+a)(\bar W'+\bar a)\), reproducing the potential, the linear
superpotential sources, and the quadratic antifield density.

\subsection{Hypermultiplet}\label{hyperapp}
We fix the component normalization using real differential operators. Let $p=(\partial_{\alpha\dot\beta})=\partial_0\one+\partial_i\sigma_i$ with the Pauli matrices. With $\partial^{\alpha\dot\alpha}$ raised as in Appendix~\ref{chiralapp} we have
\[
 \Box=\tfrac12\partial^{\alpha\dot\alpha}\partial_{\alpha\dot\alpha}=\det p=\partial_0^2-\textstyle\sum_i\partial_i^2,\qquad
 \partial_{\alpha\dot\alpha}\partial^{\beta\dot\alpha}=\delta_\alpha{}^\beta\,\Box,\qquad
 \partial^{\alpha\dot\alpha}\partial_{\alpha\dot\beta}=\delta^{\dot\alpha}{}_{\dot\beta}\,\Box .
\]
No Fourier factor of $\im$ is included. We use the real classical Grassmann convention, extending conjugation of coefficients multiplicatively. A Hermitian operator convention with order-reversing conjugation requires the corresponding fermion phases.

The fields are \(q^i,\bar q_i,\psi_\alpha,\chi_\alpha,\bar\psi_{\dot\alpha},\bar\chi_{\dot\alpha}\), with barred fields independent after complexification. Spinor indices are lowered from the left, e.g.\ \(\chi^*_\alpha=\epsilon_{\alpha\beta}\chi^{*\beta}\), and we use the ghost bilinears
\[
 \mathcal V^{\alpha\dot\alpha}=J_{ij}\gamma^{\alpha i}\bar\gamma^{\dot\alpha j},\qquad
 \mathcal D=\tfrac12\epsilon_{\alpha\beta}J_{ij}\gamma^{\alpha i}\gamma^{\beta j},\qquad
 \bar{\mathcal D}=\tfrac12\epsilon_{\dot\alpha\dot\beta}J_{ij}\bar\gamma^{\dot\alpha i}\bar\gamma^{\dot\beta j}.
\]
The rigid rules of the first sector are~\eqref{eq:hyperrules}. In the second sector
\[
 r_0\bar q_i=J_{ij}\bigl(\bar\gamma^{\dot\alpha j}\bar\psi_{\dot\alpha}-\gamma^{\alpha j}\chi_\alpha\bigr),\qquad
 r_0\chi_\alpha=\bar\gamma^{\dot\alpha i}\partial_{\alpha\dot\alpha}\bar q_i,\qquad
 r_0\bar\psi_{\dot\alpha}=\gamma^{\alpha i}\partial_{\alpha\dot\alpha}\bar q_i .
\]
In the language of Section~\ref{hyper} the two sectors are \(q_1=(q^i)\), \(\Psi_1=(\psi_\alpha,\bar\chi_{\dot\alpha})\) and \(q_2^i=-J_{ij}\bar q_j\), \(\Psi_2=(-\chi_\alpha,\bar\psi_{\dot\alpha})\), which indeed transform with identical rules. We write \(\Psi_I\), \(I=1,\dots,4\), for the components of \(\Psi_1\) in this order. The classical action is
\[
 S_0=\int d^4x\,\bigl[-\bar q_i\Box q^i
 -\bar\psi_{\dot\alpha}\partial^{\alpha\dot\alpha}\psi_\alpha
 -\bar\chi_{\dot\alpha}\partial^{\alpha\dot\alpha}\chi_\alpha\bigr],
\]
and its left fermionic Euler derivatives are
\[
 E_\psi^\alpha=-\partial^{\alpha\dot\alpha}\bar\psi_{\dot\alpha},\qquad
 E_\chi^\alpha=-\partial^{\alpha\dot\alpha}\bar\chi_{\dot\alpha},\qquad
 E_{\bar\psi}^{\dot\alpha}=-\partial^{\alpha\dot\alpha}\psi_\alpha,\qquad
 E_{\bar\chi}^{\dot\alpha}=-\partial^{\alpha\dot\alpha}\chi_\alpha .
\]
Invariance follows from the two derivative identities above, which cancel each boson--fermion pair separately. In the notation of Appendix~\ref{actions} the source densities are
\begin{align*}
 \mathcal R={}&q^*_i\,r_0q^i+\bar q^{*i}\,r_0\bar q_i
   +\psi^{*\alpha}r_0\psi_\alpha+\chi^{*\alpha}r_0\chi_\alpha
   +\bar\psi^{*\dot\alpha}r_0\bar\psi_{\dot\alpha}+\bar\chi^{*\dot\alpha}r_0\bar\chi_{\dot\alpha},\\
 \mathcal B={}&-\bar{\mathcal D}\,\psi^{*\alpha}\chi^*_\alpha
   +\mathcal D\,\bar\chi^{*\dot\alpha}\bar\psi^*_{\dot\alpha}
   -\mathcal V_{\alpha\dot\alpha}\bigl(\psi^{*\alpha}\bar\psi^{*\dot\alpha}+\chi^{*\alpha}\bar\chi^{*\dot\alpha}\bigr),
\end{align*}
together with \(\mathcal T=\sum_Z Z^*c^{\alpha\dot\alpha}\partial_{\alpha\dot\alpha}Z\) and the constant term \(-c^*_{\alpha\dot\alpha}\mathcal V^{\alpha\dot\alpha}\). The scalar square is \(r_0^2q^i=\mathcal V^{\alpha\dot\alpha}\partial_{\alpha\dot\alpha}q^i\), and in the fermion squares, for example
\[
 r_0^2\psi_\alpha=\mathcal V^{\beta\dot\beta}\partial_{\beta\dot\beta}\psi_\alpha
 +\bar{\mathcal D}\,\epsilon_{\alpha\beta}E_\chi^\beta+\mathcal V_{\alpha\dot\beta}E_{\bar\psi}^{\dot\beta},
\]
the Euler terms are those of~\eqref{defect} with the matrix read off from \(\mathcal B\). The same matrix is \(M=J\otimes D\) in the sector basis, where
\[
 D_{\alpha\beta}=\bar{\mathcal D}\,\epsilon_{\alpha\beta},\qquad
 D_{\dot\alpha\dot\beta}=\mathcal D\,\epsilon_{\dot\alpha\dot\beta},\qquad
 D_{\alpha\dot\beta}=-D_{\dot\beta\alpha}=-\mathcal V_{\alpha\dot\beta}
\]
are the components of \(D_{IJ}=\epsilon_{IJKL}x_Ky_L\), \(\epsilon_{1234}=1\), in the ordered basis \(\Psi_I\). Thus \(\kappa=1\).

\paragraph{Auxiliary fields.}
Let \(N_{Ia}=(N_{\alpha a},N_{\dot\alpha a})\), \(a=1,2\), be two linear couplings, compatible in the sense of~\eqref{F2},
\[
 \gamma^{\alpha i}N_{\alpha a}+\bar\gamma^{\dot\alpha i}N_{\dot\alpha a}=0 .
\]
We add the auxiliary fields \(F^a\) and \(G^a\) with the classical density \(J_{ab}F^aG^b\) and
\[
 \widehat\delta\psi_\alpha=r_0\psi_\alpha+N_{\alpha a}F^a,\quad
 \widehat\delta\bar\chi_{\dot\alpha}=r_0\bar\chi_{\dot\alpha}+N_{\dot\alpha a}F^a,\quad
 \widehat\delta\chi_\alpha=r_0\chi_\alpha-N_{\alpha a}G^a,\quad
 \widehat\delta\bar\psi_{\dot\alpha}=r_0\bar\psi_{\dot\alpha}+N_{\dot\alpha a}G^a .
\]
Invariance then fixes, as in~\eqref{rebuild},
\[
 \widehat\delta F^a=J_{ab}\bigl(N_{\alpha b}E_\chi^\alpha-N_{\dot\alpha b}E_{\bar\psi}^{\dot\alpha}\bigr),\qquad
 \widehat\delta G^a=J_{ab}\bigl(N_{\alpha b}E_\psi^\alpha+N_{\dot\alpha b}E_{\bar\chi}^{\dot\alpha}\bigr).
\]
The auxiliary fields couple to the sources
\(X_a=\psi^{*\alpha}N_{\alpha a}+\bar\chi^{*\dot\alpha}N_{\dot\alpha a}\) and
\(Y_a=-\chi^{*\alpha}N_{\alpha a}+\bar\psi^{*\dot\alpha}N_{\dot\alpha a}\).
At zero auxiliary antifields stationarity gives \(F^a=-J_{ab}Y_b\) and \(G^a=J_{ab}X_b\), which leaves \(-J_{ab}X_aY_b\). This reproduces \(\mathcal B\) precisely when
\[
 J_{ab}N_{Ia}N_{Jb}=-D_{IJ},
\]
which is~\eqref{F1} with \(N=\one_2\otimes(N_{Ia})\) and \(\Omega=\Omega^{-1}=J\otimes J\).
\commentO{Review: the proof of Prop.~5.1 has $D=LJL^{\mathsf T}$ and $\Omega^{-1}=-\kappa J\otimes J$, here $D=-NJN^{\mathsf T}$ and $\Omega^{-1}=+J\otimes J$. Both are right (the sign moves with the orientation, $\det U=-1$ in App.~C.2), but a referee may stumble. One clause saying so?}

We can obtain $D$ by reduction from six dimensions~\cite[Eq.~(39), arXiv version]{ElSW2020}. The vector bilinear is the bivector $x\wedge y$ of a four-dimensional chiral spinor space. Lowering its indices by the volume form gives $D$. Equivalently, two undotted variations produce $\mathcal D$ in the dotted block, two dotted ones give $\bar{\mathcal D}$ in the undotted block, and the mixed terms give $\mathcal V$. In particular $\gamma^{\alpha i}D_{\alpha J}+\bar\gamma^{\dot\alpha i}D_{\dot\alpha J}=0$.

\subsection{The reducible tensor multiplet}\label{tensorapp}

Consider the free complexified theory locally. The scalar triplet is
\(L^{ij}=L^{ji}\), the two-form is represented by
\(B=(S_{\alpha\beta},T_{\dot\alpha\dot\beta})\) with both spinors symmetric,
and the fermions are \(U^i{}_\alpha\) and \(V^i{}_{\dot\alpha}\).
The local ghosts are an odd one-form \(\xi_{\alpha\dot\alpha}\) of
ghost number one and an even scalar \(\sigma\) of ghost number two.
The auxiliary scalars \(G,\widetilde G\) are independent.

Each undotted, dotted, and internal index runs from \(1\) to \(2\).
Use \(J_{12}=1=-J_{21}\) for the internal invariant tensor and
\(\epsilon^{12}=1=-\epsilon_{12}\) for each spinor space, as in
Appendix~\ref{app:conventions}. Parentheses denote symmetrization with weight \(1/2\),
and vertical bars exclude an index from it. Define
\begin{align*}
 L_{ij} &= J_{ik}J_{j\ell}L^{k\ell}, &
 \partial^{\alpha\dot\alpha}
   &=\epsilon^{\alpha\beta}\epsilon^{\dot\alpha\dot\beta}
       \partial_{\beta\dot\beta},\\
 \Box&=\tfrac12\partial^{\alpha\dot\alpha}\partial_{\alpha\dot\alpha},
 &
 \mathcal V^{\alpha\dot\alpha}
   &=J_{ij}\gamma^{\alpha i}\bar\gamma^{\dot\alpha j},\\
 n^i{}_\alpha&=\epsilon_{\alpha\beta}\gamma^{\beta i}, &
 \widetilde n^i{}_{\dot\alpha}
   &=\epsilon_{\dot\alpha\dot\beta}\bar\gamma^{\dot\beta i}.
\end{align*}
The constant supersymmetry ghosts \(\gamma^{\alpha i}\) and
\(\bar\gamma^{\dot\alpha i}\) are commuting and independent. The translation
operator in the rigid square is
\(\mathcal V^{\alpha\dot\alpha}\partial_{\alpha\dot\alpha}\).

\paragraph{Gauge complex and rigid transformations.}
For a one-form \(X_{\alpha\dot\alpha}\) let
\((d_1 X)^S_{\alpha\beta}\) and \((d_1 X)^T_{\dot\alpha\dot\beta}\)
denote the two blocks of its gauge variation. We set
\begin{align*}
 (d_0\sigma)_{\alpha\dot\alpha} &= \partial_{\alpha\dot\alpha}\sigma,\\
 (d_1 X)^S_{\alpha\beta}
   &=\epsilon^{\dot\gamma\dot\delta}
        \partial_{(\alpha|\dot\gamma|}X_{\beta)\dot\delta},\\
 (d_1 X)^T_{\dot\alpha\dot\beta}
   &=-\epsilon^{\gamma\delta}
        \partial_{\gamma(\dot\alpha}X_{\delta\dot\beta)},\\
 H(B)_{\alpha\dot\alpha}
   &=\epsilon^{\beta\gamma}\partial_{\gamma\dot\alpha}S_{\alpha\beta}
       -\epsilon^{\dot\beta\dot\gamma}
          \partial_{\alpha\dot\beta}T_{\dot\gamma\dot\alpha}.
\end{align*}
The two blocks of \(d_1d_0\sigma\) vanish, and
\(H(d_1X)_{\alpha\dot\alpha}=0\).
In terms of the two-form with two vector slots written as bispinors,
\begin{align*}
 B_{\alpha\dot\alpha,\beta\dot\beta}
   &=-\epsilon_{\dot\alpha\dot\beta}S_{\alpha\beta}
       +\epsilon_{\alpha\beta}T_{\dot\alpha\dot\beta},\\
 \delta_X B_{\alpha\dot\alpha,\beta\dot\beta}
   &=\partial_{\alpha\dot\alpha}X_{\beta\dot\beta}
        -\partial_{\beta\dot\beta}X_{\alpha\dot\alpha}.
\end{align*}

The rigid part \(r\), with translations and gauge shifts removed, acts by
\begin{align*}
 rL^{ij}&=\gamma^{\alpha(i}U^{j)}{}_\alpha
             -\bar\gamma^{\dot\alpha(i}V^{j)}{}_{\dot\alpha},\\
 rS_{\alpha\beta}&=-J_{ij}n^i{}_{(\alpha}U^j{}_{\beta)},\\
 rT_{\dot\alpha\dot\beta}
         &=J_{ij}\widetilde n^i{}_{(\dot\alpha}V^j{}_{\dot\beta)},\\
 rU^i{}_\alpha&=Y_U^i{}_\alpha+n^i{}_\alpha G,\\
 rV^i{}_{\dot\alpha}&=Y_V^i{}_{\dot\alpha}
                         +\widetilde n^i{}_{\dot\alpha}\widetilde G,
\end{align*}
where the transformations at \(G=\widetilde G=0\) are
\begin{align*}
 Y_U^i{}_\alpha
   &=J_{jk}\bar\gamma^{\dot\beta k}
       \partial_{\alpha\dot\beta}L^{ij}
       +\bar\gamma^{\dot\beta i} H(B)_{\alpha\dot\beta},\\
 Y_V^i{}_{\dot\alpha}
   &=J_{jk}\gamma^{\beta k}\partial_{\beta\dot\alpha}L^{ij}
       +\gamma^{\beta i}H(B)_{\beta\dot\alpha}.
\end{align*}

\paragraph{Action and Euler derivatives.}
Raising the indices on \(H(B)\) gives
\(H(B)^{\alpha\dot\alpha}
=\epsilon^{\alpha\beta}\epsilon^{\dot\alpha\dot\beta}
H(B)_{\beta\dot\beta}\). The action is
\[
 S_0=\int d^4x\,
 \left[
   \tfrac12 L_{ij}\Box L^{ij}
   +\tfrac12 H(B)^{\alpha\dot\alpha}H(B)_{\alpha\dot\alpha}
   -U^i{}_\alpha J_{ij}\partial^{\alpha\dot\alpha}V^j{}_{\dot\alpha}
 \right].
\]
The two copies of \(H\) each differentiate their own field, and
\(\Box\) acts on \(L^{ij}\). Ordering the odd fields as displayed,
the left fermionic Euler derivatives are
\[
 E_{U\,i}{}^\alpha=-J_{ij}\partial^{\alpha\dot\beta}V^j{}_{\dot\beta},
 \qquad
 E_{V\,i}{}^{\dot\alpha}=J_{ij}\partial^{\beta\dot\alpha}U^j{}_\beta .
\]
The auxiliary density \(G\widetilde G\) fixes
\[
 rG=-\widetilde n^i{}_{\dot\alpha}E_{V\,i}{}^{\dot\alpha},
 \qquad
 r\widetilde G=-n^i{}_\alpha E_{U\,i}{}^\alpha .
\]
At a common derivative symbol, after extracting the minus sign from
moving a first derivative off a boson, the invariance check is
\begin{align*}
 0={}&(\Box L_{ij})\,rL^{ij}\\
 &-H(B)^{\alpha\dot\alpha}
     \left(
       \epsilon^{\beta\gamma}\partial_{\gamma\dot\alpha}rS_{\alpha\beta}
       -\epsilon^{\dot\beta\dot\gamma}\partial_{\alpha\dot\beta}
          rT_{\dot\gamma\dot\alpha}
     \right)\\
 &-Y_U^i{}_\alpha E_{U\,i}{}^\alpha
      -Y_V^i{}_{\dot\alpha}E_{V\,i}{}^{\dot\alpha}.
\end{align*}
The terms proportional to \(G,\widetilde G\) cancel against
\(r(G\widetilde G)\).

\paragraph{Gauge parameter and descent.}
The one-form in the rigid square is
\begin{equation}
\begin{aligned}
 W_{\alpha\dot\alpha}(L,S,T)={}&
  -S_{\alpha\beta}\mathcal V^{\beta\dot\beta}\epsilon_{\dot\alpha\dot\beta}
  +\epsilon_{\alpha\beta}\mathcal V^{\beta\dot\beta}T_{\dot\beta\dot\alpha}\\
 &+n^i{}_\alpha L_{ij}\widetilde n^j{}_{\dot\alpha}.
\end{aligned}
\label{tensorW}
\end{equation}
The first two terms relate the covariant two-form square to a
translation. The last term supplies its scalar-dependent gauge parameter.
The square on the bosons is
\begin{align*}
 r^2L^{ij}&=\mathcal V^{\gamma\dot\gamma}\partial_{\gamma\dot\gamma}L^{ij},\\
 r^2S_{\alpha\beta}
  &=\mathcal V^{\gamma\dot\gamma}\partial_{\gamma\dot\gamma}S_{\alpha\beta}
    +\epsilon^{\dot\gamma\dot\delta}
         \partial_{(\alpha|\dot\gamma|}W_{\beta)\dot\delta},\\
 r^2T_{\dot\alpha\dot\beta}
  &=\mathcal V^{\gamma\dot\gamma}
        \partial_{\gamma\dot\gamma}T_{\dot\alpha\dot\beta}
    -\epsilon^{\gamma\delta}
         \partial_{\gamma(\dot\alpha}W_{\delta\dot\beta)} .
\end{align*}
The auxiliary contributions vanish by symmetrization. For example
\(\gamma^{\alpha i}n^j{}_\alpha\)
is antisymmetric in \(i,j\), and
\(J_{ij}n^i{}_\alpha n^j{}_\beta\) is antisymmetric in
\(\alpha,\beta\).
The three descent identities are
\begin{equation}
\begin{aligned}
 W_{\alpha\dot\alpha}(rL,rS,rT)&=0,\\
 W_{\alpha\dot\alpha}(0,(d_1X)^S,(d_1X)^T)
   &=\partial_{\alpha\dot\alpha}
      \bigl(\mathcal V^{\beta\dot\beta}X_{\beta\dot\beta}\bigr)
     -\mathcal V^{\beta\dot\beta}
           \partial_{\beta\dot\beta}X_{\alpha\dot\alpha},\\
 \mathcal V^{\alpha\dot\alpha}W_{\alpha\dot\alpha}&=0 .
\end{aligned}
\label{descent}
\end{equation}

Adding the gauge differential to \(r\) gives \(b\), with
\begin{align*}
 bS_{\alpha\beta}&=rS_{\alpha\beta}
     +\epsilon^{\dot\gamma\dot\delta}
         \partial_{(\alpha|\dot\gamma|}\xi_{\beta)\dot\delta},\\
 bT_{\dot\alpha\dot\beta}&=rT_{\dot\alpha\dot\beta}
     -\epsilon^{\gamma\delta}\partial_{\gamma(\dot\alpha}\xi_{\delta\dot\beta)},\\
 b\xi_{\alpha\dot\alpha}&=-W_{\alpha\dot\alpha}
                             +\partial_{\alpha\dot\alpha}\sigma,\\
 b\sigma&=\mathcal V^{\alpha\dot\alpha}\xi_{\alpha\dot\alpha}.
\end{align*}
On the other local fields \(b=r\). The gauge-field square is a
translation because the \(W\) terms cancel and \(d_1d_0=0\).
On the local ghosts,~\eqref{descent} gives
\begin{align*}
 b^2\xi_{\alpha\dot\alpha}
  ={}&-W_{\alpha\dot\alpha}(rL,rS,rT)
       -W_{\alpha\dot\alpha}(0,(d_1\xi)^S,(d_1\xi)^T)\\
     &+\partial_{\alpha\dot\alpha}
          \bigl(\mathcal V^{\beta\dot\beta}\xi_{\beta\dot\beta}\bigr)
   =\mathcal V^{\beta\dot\beta}\partial_{\beta\dot\beta}\xi_{\alpha\dot\alpha},\\
 b^2\sigma
  ={}&-\mathcal V^{\alpha\dot\alpha}W_{\alpha\dot\alpha}
        +\mathcal V^{\alpha\dot\alpha}\partial_{\alpha\dot\alpha}\sigma
   =\mathcal V^{\alpha\dot\alpha}\partial_{\alpha\dot\alpha}\sigma.
\end{align*}
The plus sign in \(b\sigma\) ensures closure at both ghost stages.
With \(b_0\) the differential before adding the auxiliaries, the
fermion squares are
\begin{align*}
 b_0^2 U^i{}_\alpha
   &=\mathcal V^{\beta\dot\beta}\partial_{\beta\dot\beta}U^i{}_\alpha
      +n^i{}_\alpha\widetilde n^j{}_{\dot\beta} E_{V\,j}{}^{\dot\beta},\\
 b_0^2 V^i{}_{\dot\alpha}
   &=\mathcal V^{\beta\dot\beta}\partial_{\beta\dot\beta}V^i{}_{\dot\alpha}
      +\widetilde n^i{}_{\dot\alpha} n^j{}_\beta E_{U\,j}{}^\beta .
\end{align*}
The variations of \(G,\widetilde G\) cancel the Euler terms. The two
auxiliary couplings are generically independent, so the closure argument
of Section~\ref{closure} also applies to the auxiliary fields. Writing the constant
translation ghost in the dual bispinor basis, the full off-shell
differential adds \(c^{\alpha\dot\alpha}\partial_{\alpha\dot\alpha}\) to
\(b\) on every local generator and acts on the constant ghosts by
\[
 \widehat s\,c^{\alpha\dot\alpha}=-\mathcal V^{\alpha\dot\alpha},
 \qquad
 \widehat s\,\gamma^{\alpha i}=\widehat s\,\bar\gamma^{\dot\alpha i}=0 .
\]

\paragraph{BV master actions.}
For each symmetric tensor, the antifield contraction sums over both
indices in the dual symmetric pairing. The reduced linear and
quadratic densities are
\begin{align*}
 \mathcal R_{\mathrm{red}}={}&
  L^*_{ij}\,rL^{ij}
  +S^{*\alpha\beta}\,bS_{\alpha\beta}
  +T^{*\dot\alpha\dot\beta}\,bT_{\dot\alpha\dot\beta}\\
 &+U_i^{*\alpha}\,Y_U^i{}_\alpha
  +V_i^{*\dot\alpha}\,Y_V^i{}_{\dot\alpha}\\
 &+\xi^{*\alpha\dot\alpha}
      \bigl(-W_{\alpha\dot\alpha}+\partial_{\alpha\dot\alpha}\sigma\bigr)
  +\sigma^*\mathcal V^{\alpha\dot\alpha}\xi_{\alpha\dot\alpha},\\
 \mathcal B={}&-
     \bigl(U_i^{*\alpha}n^i{}_\alpha\bigr)
     \bigl(V_j^{*\dot\beta}\widetilde n^j{}_{\dot\beta}\bigr).
\end{align*}
The off-shell linear density and the local translation densities are
\begin{align*}
 \mathcal R_{\mathrm{off}}={}&\mathcal R_{\mathrm{red}}
    +U_i^{*\alpha} n^i{}_\alpha G
    +V_i^{*\dot\alpha}\widetilde n^i{}_{\dot\alpha}\widetilde G
    +G^*rG+\widetilde G^*r\widetilde G,\\
 \mathcal T_{\mathrm{red}}={}&
  L^*_{ij}c^{\beta\dot\beta}\partial_{\beta\dot\beta}L^{ij}
  +S^{*\alpha\gamma}c^{\beta\dot\beta}
       \partial_{\beta\dot\beta}S_{\alpha\gamma}
  +T^{*\dot\alpha\dot\gamma}c^{\beta\dot\beta}
       \partial_{\beta\dot\beta}T_{\dot\alpha\dot\gamma}\\
 &+U_i^{*\alpha}c^{\beta\dot\beta}\partial_{\beta\dot\beta}U^i{}_\alpha
  +V_i^{*\dot\alpha}c^{\beta\dot\beta}\partial_{\beta\dot\beta}V^i{}_{\dot\alpha}\\
 &+\xi^{*\alpha\dot\alpha}c^{\beta\dot\beta}
        \partial_{\beta\dot\beta}\xi_{\alpha\dot\alpha}
  +\sigma^*c^{\beta\dot\beta}\partial_{\beta\dot\beta}\sigma,\\
 \mathcal T_{\mathrm{off}}={}&\mathcal T_{\mathrm{red}}
    +G^*c^{\beta\dot\beta}\partial_{\beta\dot\beta}G
    +\widetilde G^*c^{\beta\dot\beta}\partial_{\beta\dot\beta}\widetilde G .
\end{align*}
With the constant ghost source outside the integral, the master actions are
\begin{align*}
 S_{\mathrm{off}}
 &=S_0+\int d^4x\,
    \bigl(G\widetilde G+\mathcal R_{\mathrm{off}}+\mathcal T_{\mathrm{off}}\bigr)
       -c^*_{\alpha\dot\alpha}\mathcal V^{\alpha\dot\alpha},\\
 S_{\mathrm{red}}
 &=S_0+\int d^4x\,
    \bigl(\mathcal R_{\mathrm{red}}+\mathcal T_{\mathrm{red}}+\mathcal B\bigr)
       -c^*_{\alpha\dot\alpha}\mathcal V^{\alpha\dot\alpha}.
\end{align*}
On \(G^*=\widetilde G^*=0\), the stationarity conditions give
\[
 G=-V_i^{*\dot\alpha}\widetilde n^i{}_{\dot\alpha},
 \qquad
 \widetilde G=-U_i^{*\alpha}n^i{}_\alpha .
\]
Substitution yields \(\mathcal B\). The quadratic density involves only
the two fermion antifields.

\subsection{Gauge sources and the ten-dimensional vector multiplet}\label{ymapp}

Let \(m,n=0,\ldots,9\), \(\alpha,\beta=1,\ldots,16\), and
\(\eta_{mn}=\operatorname{diag}(-1,+1,\ldots,+1)\).
Here \(\alpha,\beta\) are chiral ten-dimensional indices.
Use a gauge-algebra basis \(T_a\) with
\[
 [T_b,T_c]=f^a{}_{bc}T_a,\qquad
 \kappa_{ab}=\operatorname{tr}(T_aT_b),\qquad
 \kappa^{ab}\kappa_{bc}=\delta^a{}_c .
\]
The invariant trace form is taken to be nondegenerate. The antifields
\(A_a^{*m},\lambda^*_{a\alpha},\omega_a^*\) are in the canonical
dual color basis. For all adjoint fields \(X\), with any additional
indices suppressed in the definition of \(D_m\), set
\begin{align*}
 (D_mX)^a&=\partial_mX^a+f^a{}_{bc}A_m^bX^c,\\
 F^a_{mn}&=\partial_m A_n^a-\partial_n A_m^a+f^a{}_{bc}A_m^bA_n^c,
 &F^{a\,mn}&=\eta^{mp}\eta^{nq}F^a_{pq}.
\end{align*}
Use the symmetric chiral blocks of Appendix~\ref{app:conventions} and define
\begin{align*}
 \Gamma^m_{\alpha\rho}\widetilde\Gamma^{n\rho\beta}
  +\Gamma^n_{\alpha\rho}\widetilde\Gamma^{m\rho\beta}
   &=2\eta^{mn}\delta_\alpha{}^\beta,\\
 (\Gamma^{mn})^\alpha{}_\beta
   &=\tfrac12\bigl(
       \widetilde\Gamma^{m\alpha\rho}\Gamma^n_{\rho\beta}
      -\widetilde\Gamma^{n\alpha\rho}\Gamma^m_{\rho\beta}\bigr),\\
 w^m&=\gamma^\alpha\Gamma^m_{\alpha\beta}\gamma^\beta,\qquad v^m=w^m,\\
 K^{\alpha\beta}
   &=\tfrac12 w_m\widetilde\Gamma^{m\alpha\beta}
                              -\gamma^\alpha\gamma^\beta .
\end{align*}
Vector indices are lowered by \(\eta_{mn}\).
The rigid transformations and the classical action are
\begin{align*}
 r A_m^a &=-\gamma^\alpha\Gamma_{m,\alpha\beta}\lambda^{a\beta},\\
 r\lambda^{a\alpha}
   &=\tfrac12 F^a_{mn}(\Gamma^{mn})^\alpha{}_\beta\gamma^\beta,\\
 S_0&=\int d^{10}x\,\kappa_{ab}
   \left[-\tfrac14 F^a_{mn}F^{b\,mn}
       -\tfrac12\lambda^{a\alpha}\Gamma^m_{\alpha\beta}
                                      (D_m\lambda)^{b\beta}\right].
\end{align*}
The antifield-independent differential \(b_0\) with translations
stripped off is
\begin{align*}
 b_0A_m^a
  &=\partial_m\omega^a+f^a{}_{bc}A_m^b\omega^c
                  -\gamma^\alpha\Gamma_{m,\alpha\beta}\lambda^{a\beta},\\
 b_0\lambda^{a\alpha}
  &=\tfrac12 F^a_{mn}(\Gamma^{mn})^\alpha{}_\beta\gamma^\beta
                    -f^a{}_{bc}\omega^b\lambda^{c\alpha},\\
 b_0\omega^a
  &=-\tfrac12 f^a{}_{bc}\omega^b\omega^c+w^m A_m^a .
\end{align*}
The source densities in canonical dual color components are
\begin{align*}
 \mathcal R&=A_a^{*m}b_0A_m^a
           +\lambda^*_{a\alpha}b_0\lambda^{a\alpha}
           +\omega_a^* b_0\omega^a,\\
 \mathcal B&=-\tfrac12\kappa^{ab}\lambda^*_{a\alpha}
                                       K^{\alpha\beta}\lambda^*_{b\beta}\\
   &=-\tfrac14\kappa^{ab}w_m\lambda^*_{a\alpha}
                     \widetilde\Gamma^{m\alpha\beta}\lambda^*_{b\beta}
       +\tfrac12\kappa^{ab}
               (\lambda^*_{a\alpha}\gamma^\alpha)
               (\lambda^*_{b\beta}\gamma^\beta),\\
 \mathcal T&=A_a^{*m}c^n\partial_n A_m^a
       +\lambda^*_{a\alpha}c^n\partial_n\lambda^{a\alpha}
       +\omega_a^*c^n\partial_n\omega^a.
\end{align*}
The master action and the left gaugino Euler derivative are
\begin{align*}
 S_{\rm BV}&=S_0+\int d^{10}x\,(\mathcal R+\mathcal B+\mathcal T)-c_m^*w^m,\\
 E_{\lambda\,a\alpha}
      &=-\kappa_{ab}\Gamma^m_{\alpha\beta}(D_m\lambda)^{b\beta},
 &M^{a\alpha,b\beta}&=-\kappa^{ab}K^{\alpha\beta}.
\end{align*}
The inverse color form in \(M\) contracts the dual color slots of the
two antifields.

\paragraph{Invariance and closure.}
In the variation of \(S_0\), integrating the \(F^a_{mn}(D_p\lambda)^{b\alpha}\)
term by parts isolates the completely antisymmetric Clifford term,
which vanishes by \((D_{[m} F_{np]})^a=0\).
The remaining derivative term cancels against the variation of the
gauge kinetic term. The cubic gaugino term vanishes by
\(\Gamma_{m,(\alpha\beta}\Gamma^m_{\rho)\sigma}=0\)
using the invariance of \(\kappa_{ab}\), the color bracket, and the odd
statistics of \(\lambda^{a\alpha}\).

For a commuting derivative symbol \(p_m\), define
\begin{align*}
 B^m_\alpha&=\Gamma^m_{\alpha\beta}\gamma^\beta,
 & P_{m\alpha}&=-\eta_{mn}B^n_\alpha,\\
 \widetilde\Gamma(p)^{\alpha\beta}&=p_m\widetilde\Gamma^{m\alpha\beta},
 & \Gamma(p)_{\alpha\beta}&=p_m\Gamma^m_{\alpha\beta},\\
 Y^{\alpha n}&=\widetilde\Gamma(p)^{\alpha\beta}B^n_\beta-\gamma^\alpha p^n .
\end{align*}
Differentiating the cubic Fierz identity for \(\gamma^\alpha\) gives
\[
 B^m_\alpha\eta_{mn}B^n_\beta
          =-\tfrac12 w_m\Gamma^m_{\alpha\beta}.
\]
Together with the Clifford relations it gives
\begin{align*}
 P_{m\alpha}Y^{\alpha n}
   &=(w^k p_k)\delta_m{}^n-p_m w^n,\\
 Y^{\alpha m}P_{m\beta}
   &=(w^k p_k)\delta^\alpha{}_\beta-K^{\alpha\rho}\Gamma(p)_{\rho\beta}.
\end{align*}
Varying \(F^a_{mn}\) gives
\(rF^a_{mn}=(D_m rA_n)^a-(D_n rA_m)^a\). The linearized
calculation therefore extends to the covariant square.
\begin{align*}
 r^2 A_m^a&=w^nF^a_{nm}
          =w^n\partial_n A_m^a-(D_m(w^n A_n))^a,\\
 r^2\lambda^{a\alpha}
   &=w^m(D_m\lambda)^{a\alpha}
                  -K^{\alpha\rho}\Gamma^m_{\rho\beta}(D_m\lambda)^{a\beta}.
\end{align*}
The term \(+w^m A_m^a\) in \(b_0\omega^a\) cancels the gauge part
in the connection square and converts the covariant gaugino
translation to an ordinary translation. On the ghost, the Jacobi
identity and \(w^m\gamma^\alpha\Gamma_{m,\alpha\beta}=0\) give the last
of the following equations:
\begin{align*}
 b_0^2 A_m^a&=w^n\partial_n A_m^a,\\
 b_0^2\lambda^{a\alpha}
     &=w^m\partial_m\lambda^{a\alpha}-M^{a\alpha,b\beta}E_{\lambda\,b\beta},\\
 b_0^2\omega^a&=w^m(D_m\omega)^a
                      -w^m f^a{}_{bc}A_m^b\omega^c
                =w^m\partial_m\omega^a .
\end{align*}
The constant source gives \(s c^m=-w^m\), removing the translation
in the square of the antifield-independent differential.

On the real nine-plane in Section~\ref{sym}, the normalization of the
auxiliary pairing can be written as
\[
 K^{\alpha\beta}=\sum_{A=1}^{7}N_A^\alpha(\gamma)N_A^\beta(\gamma),
 \qquad
 \tfrac12\kappa_{ab}\delta^{AB}G_A^aG_B^b,
\]
where \(N_A^\alpha(\gamma)\) are the seven linear auxiliary columns.
The second expression is the auxiliary classical density, with the
positive identity pairing \(\delta^{AB}\) on the seven auxiliary
slots, per gauge component.

\subsection{Lower-dimensional vector multiplets}\label{lowervector}
For an explicit uniform convention take the same action and source formulas in $d=3,4,6$ with $2(d-2)$ real spinor components. In the block matrices of Appendix~\ref{app:conventions} replace the octonions by $\R,\C,\HH$ respectively, using left multiplication by the basis including the unit and one final diagonal Clifford matrix. The projector calculation is unchanged. For $\gamma=(x,y)$ the columns $n_a=(xe_a,ye_a)$ for the imaginary units now work on the entire real ghost space, by associativity and polarization of the norm~\cite{Evans1994b}. Thus the exact quadratic density is $-\tfrac12\sum_a(\lambda^*n_a)^2$. The four-dimensional minimal vector has one column, with opposite phases on the two Weyl factors. For the $\cN=2$ vector set $\partial_4=\partial_5=0$ in the six-dimensional formulas, keep $A_4,A_5$ and retain their terms in $w^m A_m$. Right multiplication by the three imaginary quaternions gives the triplet. At a chiral rank-two ghost their complexifications remain independent, since right multiplication on an invertible complex quaternion is faithful.
\section{Five-planes of the hypermultiplet}\label{app:fiveplanes}
\subsection{The normal form}\label{app:normal}
We show that a five-plane $W$ admits a compatible factorization exactly when it has the form~\eqref{normal}. The proof of Proposition~\ref{prop:five} leaves just two possibilities. Every row combination has rank at most three, and a generic one has rank three since two projections of rank at most two cannot jointly embed a five-plane. Choose independent generic rows with images $X,Y$. We will exclude coincident hyperplanes and show that distinct ones determine $\Pi$ by intersection.

Suppose first $X=Y=H$. Then $W$ is a hyperplane in $H\oplus H$. Write $y=Tx+z$ for $x\in H$ and $z$ arbitrary in a two-plane $Z\subset H$. Restrict the covector $n$ to $H$. The coefficients linear in $z$ in $x^{\mathsf T}n=0$ remove all $z$-dependence from this restriction. The remaining quadratic equation makes it $Ax$ with $A$ skew on $H$. The other row gives $z^{\mathsf T}Ax=0$ for every $z,x$. A skew form on a three-space with a two-dimensional radical vanishes. All values thus lie in the same line $H^\circ$ in each sector. This is insufficient since $D$ has generic rank two here (take independent $x,y$).

We are left with distinct hyperplanes $X=\ker a$, $Y=\ker b$. The three equations cutting out $W$ are
\[
 a(x)=b(y)=0,\qquad f(x)+g(y)=0 .
\]
To determine the last equation, use the same rank bound for every linear combination of the rows. For each $t\ne0$ the image of $x+ty$ is proper. Some nonzero covector $d$ therefore has $(d,td)$ in the span of $(a,0),(0,b),(f,g)$. The last coefficient is nonzero by independence of $a,b$. Reducing modulo $\langle a,b\rangle$ gives $[g]=t[f]$ for every such $t$. Thus both $f,g$ lie in $\langle a,b\rangle$. After subtracting the first two equations the last becomes
$\lambda b(x)+\mu a(y)=0$ with $\lambda\mu\ne0$, since both projections have rank three. Consequently $\Pi=X\cap Y$ works in~\eqref{normal}. The two projected vectors of any generator of $W/(\Pi\oplus \Pi)$ are independent in $S/\Pi$.

Conversely, in the basis $(k_1,k_2,p,q)$ adapted to~\eqref{normal} we have exactly $P=[C\mid t\one_2]$. The construction of Proposition~\ref{prop:five} applies, with a constant volume factor absorbed in the pairing. Each row combination now has image $\Pi+\C(\alpha p+\beta q)$, of dimension three. The intersection of all these images is $\Pi$. This also proves the equivalent criterion, since under the two image conditions we can choose two distinct image hyperplanes and repeat the preceding argument.

\subsection{Real orbits and couplings}\label{app:real}
We use the real structure $j$ and the planes $W_\R$ of Section~\ref{real}.

\paragraph{The orbits.}
The planes $W_\R$ exhaust the real five-planes of the form~\eqref{normal}: the invariant quotient line of $W/(\Pi\oplus \Pi)$ has a real generator, which lifts by averaging with its conjugate. For fixed $\Pi$ the row group $SU(2)_R$ changes $[p]$ into $\alpha[p]+\beta[jp]$ with $|\alpha|^2+|\beta|^2=1$. Together with a real rescaling this reaches every nonzero quotient vector.

On $S$ the Lorentz and phase groups act by $(g,\overline g)$ with $|\det g|=1$. In the split case $\Pi$ is a line and its $j$-image, so transitivity follows from transitivity on complex lines. Otherwise $\Pi$ is the graph of an invertible map $f:S_L\to S_R$. Stability says $f\overline f=-\one$. The antilinear map $z\mapsto\overline f\,\overline z$ squares to $-1$. Any nonzero vector and its image form a complex basis, so all such maps are conjugate. A positive real rescaling of the basis fixes the determinant modulus without changing the map.

\paragraph{The real couplings.}
Put $U=[k,jk,p,jp]$ for the two representatives in the table of Section~\ref{real}. In both cases $\det U=-1$. Put
\[
 A=\begin{pmatrix}a&b\\-\overline b&\overline a\end{pmatrix},
 \qquad P=[A\mid t\one_2]U^{\mathsf T},\qquad
 n=U^{-\mathsf T}\begin{pmatrix}t\one_2\\-A\end{pmatrix}.
\]
Then $Pn=0$ and $D=-nJn^{\mathsf T}$ by transformation of the volume form. In particular the sign of the adapted volume matters. The entries $n_{Ia}$ are the couplings $N_{Ia}$ of Appendix~\ref{hyperapp}, and $D=-nJn^{\mathsf T}$ is the condition $J_{ab}N_{Ia}N_{Jb}=-D_{IJ}$ found there.

On the real slice we identify dotted and undotted indices through the Hermitian derivative matrix $(\partial_{\alpha\dot\beta})$ and impose
\[
 \bar q_i=\overline{q^i},\qquad
 \bar\psi_{\dot\alpha}=\overline{\psi_\alpha},\qquad
 \chi_\alpha=\overline{\bar\chi_{\dot\alpha}},\qquad
 G^a=-J_{ab}\overline{F^b}.
\]
The ghost condition $PH=R\overline P$ reads $\bar\gamma^{\dot\alpha i}=-J_{ij}\overline{\gamma^{\alpha j}}$, and $nR=H\overline n$ reads $N_{\dot\alpha a}=-J_{ab}\overline{N_{\alpha b}}$. The rigid rules of Appendix~\ref{hyperapp}, including $\widehat\delta F^a$ and $\widehat\delta G^a$, are then compatible with conjugation, and the auxiliary density becomes
\[
 J_{ab}F^aG^b=\overline{F^a}F^a .
\]
The two complex fields $F^a$ give four real components. The columns have full rank at $t\ne0$ and also at $t=0$ for $A\ne0$. The criterion of Section~\ref{closure} gives closure.

For the $(0,0)$ type the variables of~\eqref{fiverules} are obtained as
\[
 \lambda=\sigma_3\begin{pmatrix}k^I\Psi_I\\(jk)^I\Psi_I\end{pmatrix},\qquad
 \eta=\begin{pmatrix}p^I\Psi_I\\(jp)^I\Psi_I\end{pmatrix},\qquad
 q=\begin{pmatrix}q^1\\q^2\end{pmatrix},\qquad
 F=\sigma_3\begin{pmatrix}F^1\\F^2\end{pmatrix},
\]
with $\Psi_I=(\psi_\alpha,\bar\chi_{\dot\alpha})$ as in Appendix~\ref{hyperapp}.
Then $A=\mathcal A\sigma_3$ and the rules of Appendix~\ref{hyperapp} turn into~\eqref{fiverules}.

\section{A nonlinear test of compatibility}\label{nonlinear}
For a finite-dimensional check take three odd coordinates $\psi_i$, one even ghost $g$ of degree one and a square-zero rigid generator. Define $f_i=\tfrac12\epsilon_{ijk}\psi_j\psi_k$ and
\[
 S=g\psi_i^* f_i-\tfrac12 g^2\sum_i(\psi_i^*)^2,\qquad S_0=0 .
\]
The term linear in antifields in the master equation vanishes by Jacobi, or directly because $f_j\partial_j f_i=0$. The coefficient quadratic in antifields vanishes by antisymmetry of $\epsilon_{ijk}$ against $\psi_i^*\psi_j^*$. Thus this is a solution of the classical master equation. The rank-sized factorization is $N=g\one$, $\Omega=\one$. With $\rho=0$,~\eqref{rebuild} gives $\widehat s F=0$, but
\[
 \widehat s^2\psi_i=g^2\epsilon_{ijk}F_j\psi_k .
\]
Here~\eqref{F2} fails. This algebraic example tests the implication from the master equation alone. It is not intended as a proper BV resolution of a dynamical theory.

\raggedright
\commentO{Review: before submission run the refs check. Several arXiv-only entries may have journal versions (Maggiore hep-th/9412092, Geyer--M\"ulsch hep-th/0104188, Faux 1610.07822, Kato--Miyake hep-th/0512269, Losev--Lysov 2312.13999, BKK 2511.01810). Also Antonio's funding in the acknowledgments.}


\begin{thebibliography}{100}

\bibitem{BV81} I.~A.~Batalin and G.~A.~Vilkovisky,
``Gauge algebra and quantization,''
Phys.\ Lett.\ B \textbf{102} (1981) 27.

\bibitem{HenneauxTeitelboim} M.~Henneaux and C.~Teitelboim,
\textsl{Quantization of Gauge Systems},
Princeton University Press (1992).

\bibitem{GomisParisSamuel} J.~Gomis, J.~Par\'{i}s and S.~Samuel,
``Antibracket, antifields and gauge theory quantization,''
Phys.\ Rept.\ \textbf{259} (1995) 1,
\href{https://arxiv.org/abs/hep-th/9412228}{arXiv:hep-th/9412228}.

\bibitem{GrassiHulik2024} P.~A.~Grassi and O.~Hul\'{i}k,
``BV formalism and partition functions,''
SciPost Phys.\ \textbf{18} (2025) 202,
\href{https://arxiv.org/abs/2410.18285}{arXiv:2410.18285}.

\bibitem{BBOW1990} L.~Baulieu, M.~Bellon, S.~Ouvry and J.~C.~Wallet,
``Batalin--Vilkovisky analysis of supersymmetric systems,''
Phys.\ Lett.\ B \textbf{252} (1990) 387.

\bibitem{BHW1996} F.~Brandt, M.~Henneaux and A.~Wilch,
``Global symmetries in the antifield formalism,''
Phys.\ Lett.\ B \textbf{387} (1996) 320,
\href{https://arxiv.org/abs/hep-th/9606172}{arXiv:hep-th/9606172}.

\bibitem{BHW1997} F.~Brandt, M.~Henneaux and A.~Wilch,
``Extended antifield formalism,''
Nucl.\ Phys.\ B \textbf{510} (1998) 640,
\href{https://arxiv.org/abs/hep-th/9705007}{arXiv:hep-th/9705007}.

\bibitem{Maggiore:1994xw} N.~Maggiore,
``Off-shell formulation of $N=2$ super Yang--Mills theories coupled to matter without auxiliary fields,''
\href{https://arxiv.org/abs/hep-th/9412092}{arXiv:hep-th/9412092}.

\bibitem{LosevLysov} A.~Losev and V.~Lysov,
``BV-refinement of the on-shell supersymmetry and localization,''
\href{https://arxiv.org/abs/2312.13999}{arXiv:2312.13999}.

\bibitem{SiegelRocek} W.~Siegel and M.~Ro\v{c}ek,
``On off-shell supermultiplets,''
Phys.\ Lett.\ B \textbf{105} (1981) 275.

\bibitem{Geyer} B.~Geyer and D.~M\"ulsch,
``Algebraic renormalization of twisted $N=2$ supersymmetry with $Z=2$ central extension,''
\href{https://arxiv.org/abs/hep-th/0104188}{arXiv:hep-th/0104188}.

\bibitem{AKLL2007} V.~Alexandrov, D.~Krotov, A.~Losev and V.~Lysov,
``Materializing superghosts,''
JETP Lett.\ \textbf{86} (2007) 439,
\href{https://arxiv.org/abs/0707.1906}{arXiv:0707.1906}.

\bibitem{GPPvN2002} P.~A.~Grassi, G.~Policastro, M.~Porrati and P.~van~Nieuwenhuizen,
``Covariant quantization of superstrings without pure spinor constraints,''
JHEP \textbf{10} (2002) 054,
\href{https://arxiv.org/abs/hep-th/0112162}{arXiv:hep-th/0112162}.

\bibitem{GrassiWyllard2005} P.~A.~Grassi and N.~Wyllard,
``Lower-dimensional pure-spinor superstrings,''
JHEP \textbf{12} (2005) 007,
\href{https://arxiv.org/abs/hep-th/0509140}{arXiv:hep-th/0509140}.

\bibitem{Berkovits1993} N.~Berkovits,
``A ten-dimensional super-Yang--Mills action with off-shell supersymmetry,''
Phys.\ Lett.\ B \textbf{318} (1993) 104,
\href{https://arxiv.org/abs/hep-th/9308128}{arXiv:hep-th/9308128}.

\bibitem{Evans1994a} J.~M.~Evans,
``Supersymmetry algebras and Lorentz invariance for $d=10$ super Yang--Mills,''
Phys.\ Lett.\ B \textbf{334} (1994) 105,
\href{https://arxiv.org/abs/hep-th/9404190}{arXiv:hep-th/9404190}.

\bibitem{BBBM2007} L.~Baulieu, N.~Berkovits, G.~Bossard and A.~Martin,
``Ten-dimensional super-Yang--Mills with nine off-shell supersymmetries,''
Phys.\ Lett.\ B \textbf{658} (2008) 249,
\href{https://arxiv.org/abs/0705.2002}{arXiv:0705.2002}.

\bibitem{Parent} G.~Barnich, M.~Grigoriev, A.~Semikhatov and I.~Tipunin,
``Parent field theory and unfolding in BRST first-quantized terms,''
Commun.\ Math.\ Phys.\ \textbf{260} (2005) 147,
\href{https://arxiv.org/abs/hep-th/0406192}{arXiv:hep-th/0406192}.

\bibitem{Baez2002} J.~C.~Baez,
``The octonions,''
Bull.\ Amer.\ Math.\ Soc.\ \textbf{39} (2002) 145,
\href{https://arxiv.org/abs/math/0105155}{arXiv:math/0105155}.

\bibitem{Radon} J.~Radon,
``Lineare Scharen orthogonaler Matrizen,''
Abh.\ Math.\ Sem.\ Univ.\ Hamburg \textbf{1} (1922) 1.

\bibitem{LabastidaMarino1995} J.~M.~F.~Labastida and M.~Mari\~no,
``Non-abelian monopoles on four-manifolds,''
Nucl.\ Phys.\ B \textbf{448} (1995) 373,
\href{https://arxiv.org/abs/hep-th/9504010}{arXiv:hep-th/9504010}.

\bibitem{Faux} M.~Faux,
``The conformal hyperplet,''
\href{https://arxiv.org/abs/1610.07822}{arXiv:1610.07822}.

\bibitem{Fayet1976} P.~Fayet,
``Fermi--Bose hypersymmetry,''
Nucl.\ Phys.\ B \textbf{113} (1976) 135.

\bibitem{Sohnius1978} M.~F.~Sohnius,
``Supersymmetry and central charges,''
Nucl.\ Phys.\ B \textbf{138} (1978) 109.

\bibitem{Kato} J.~Kato and A.~Miyake,
``Topological hypermultiplet on $N=2$ twisted superspace in four dimensions,''
\href{https://arxiv.org/abs/hep-th/0512269}{arXiv:hep-th/0512269}.

\bibitem{Brandt1998} F.~Brandt,
``Deformations of global symmetries in the extended antifield formalism,''
J.\ Math.\ Phys.\ \textbf{40} (1999) 1023,
\href{https://arxiv.org/abs/hep-th/9804153}{arXiv:hep-th/9804153}.

\bibitem{GatesRana1995} S.~J.~Gates Jr.\ and L.~Rana,
``A theory of spinning particles for large $N$-extended supersymmetry,''
Phys.\ Lett.\ B \textbf{352} (1995) 50,
\href{https://arxiv.org/abs/hep-th/9504025}{arXiv:hep-th/9504025}.

\bibitem{PashnevToppan} A.~Pashnev and F.~Toppan,
``On the classification of $N$-extended supersymmetric quantum mechanical systems,''
J.\ Math.\ Phys.\ \textbf{42} (2001) 5257,
\href{https://arxiv.org/abs/hep-th/0010135}{arXiv:hep-th/0010135}.

\bibitem{KRT2005} Z.~Kuznetsova, M.~Rojas and F.~Toppan,
``Classification of irreps and invariants of the $N$-extended supersymmetric quantum mechanics,''
JHEP \textbf{03} (2006) 098,
\href{https://arxiv.org/abs/hep-th/0511274}{arXiv:hep-th/0511274}.

\bibitem{Pestun} V.~Pestun,
``Localization of gauge theory on a four-sphere and supersymmetric Wilson loops,''
Commun.\ Math.\ Phys.\ \textbf{313} (2012) 71,
\href{https://arxiv.org/abs/0712.2824}{arXiv:0712.2824}.

\bibitem{BKK} L.~Borsten, D.~Kanakaris and H.~Kim,
``Localisation with on-shell supersymmetry algebras via the Batalin--Vilkovisky formalism: localisation as gauge fixing,''
\href{https://arxiv.org/abs/2511.01810}{arXiv:2511.01810}.

\bibitem{ESW2018} R.~Eager, I.~Saberi and J.~Walcher,
``Nilpotence varieties,''
Annales Henri Poincar\'e \textbf{22} (2021) 1319,
\href{https://arxiv.org/abs/1807.03766}{arXiv:1807.03766}.

\bibitem{ElSW2020} C.~Elliott, P.~Safronov and B.~R.~Williams,
``A taxonomy of twists of supersymmetric Yang--Mills theory,''
Selecta Math.\ \textbf{28} (2022) 73,
\href{https://arxiv.org/abs/2002.10517}{arXiv:2002.10517}.

\bibitem{GIKOS1984} A.~Galperin, E.~Ivanov, S.~Kalitzin, V.~Ogievetsky and E.~Sokatchev,
``Unconstrained $N=2$ matter, Yang--Mills and supergravity theories in harmonic superspace,''
Class.\ Quant.\ Grav.\ \textbf{1} (1984) 469
[Erratum: \textbf{2} (1985) 127].

\bibitem{GIOS} A.~S.~Galperin, E.~A.~Ivanov, V.~I.~Ogievetsky and E.~S.~Sokatchev,
\textsl{Harmonic Superspace},
Cambridge University Press (2001).

\bibitem{KLR1984} A.~Karlhede, U.~Lindstr\"om and M.~Ro\v{c}ek,
``Self-interacting tensor multiplets in $N=2$ superspace,''
Phys.\ Lett.\ B \textbf{147} (1984) 297.

\bibitem{LR1988} U.~Lindstr\"om and M.~Ro\v{c}ek,
``New hyperk\"ahler metrics and new supermultiplets,''
Commun.\ Math.\ Phys.\ \textbf{115} (1988) 21.

\bibitem{Kuzenko2010} S.~M.~Kuzenko,
``Lectures on nonlinear sigma-models in projective superspace,''
J.\ Phys.\ A \textbf{43} (2010) 443001,
\href{https://arxiv.org/abs/1004.0880}{arXiv:1004.0880}.

\bibitem{Nilsson1986}
B.~E.~W.~Nilsson,
``Off-shell fields for the ten-dimensional supersymmetric Yang--Mills theory,''
G\"oteborg preprint ITP-81-6 (1981), unpublished;
``Pure spinors as auxiliary fields in the ten-dimensional supersymmetric Yang--Mills theory,''
Class.\ Quant.\ Grav.\ \textbf{3} (1986) L41.

\bibitem{Howe1991a}
P.~S.~Howe,
``Pure spinor lines in superspace and ten-dimensional supersymmetric theories,''
Phys.\ Lett.\ B \textbf{258} (1991) 141
[Addendum: \textbf{259} (1991) 511].

\bibitem{Howe1991b}
P.~S.~Howe,
``Pure spinors, function superspaces and supergravity theories in ten and eleven dimensions,''
Phys.\ Lett.\ B \textbf{273} (1991) 90.

\bibitem{Berkovits2000} N.~Berkovits,
``Super-Poincar\'e covariant quantization of the superstring,''
JHEP \textbf{04} (2000) 018,
\href{https://arxiv.org/abs/hep-th/0001035}{arXiv:hep-th/0001035}.

\bibitem{MovshevSchwarz}
M.~Movshev and A.~S.~Schwarz,
``On maximally supersymmetric Yang--Mills theories,''
Nucl.\ Phys.\ B \textbf{681} (2004) 324,
\href{https://arxiv.org/abs/hep-th/0311132}{arXiv:hep-th/0311132}.

\bibitem{Cederwall2013} M.~Cederwall,
``Pure spinor superfields --- an overview,''
Springer Proc.\ Phys.\ \textbf{153} (2014) 61,
\href{https://arxiv.org/abs/1307.1762}{arXiv:1307.1762}.

\bibitem{EHSW2021}
R.~Eager, F.~Hahner, I.~Saberi and B.~R.~Williams,
``Perspectives on the pure spinor superfield formalism,''
J.\ Geom.\ Phys.\ \textbf{180} (2022) 104626,
\href{https://arxiv.org/abs/2111.01162}{arXiv:2111.01162}.

\bibitem{Witten1988} E.~Witten,
``Topological quantum field theory,''
Commun.\ Math.\ Phys.\ \textbf{117} (1988) 353.

\bibitem{BaulieuSinger1988} L.~Baulieu and I.~M.~Singer,
``Topological Yang--Mills symmetry,''
Nucl.\ Phys.\ B Proc.\ Suppl.\ \textbf{5} (1988) 12.

\bibitem{VafaWitten1994} C.~Vafa and E.~Witten,
``A strong coupling test of S-duality,''
Nucl.\ Phys.\ B \textbf{431} (1994) 3,
\href{https://arxiv.org/abs/hep-th/9408074}{arXiv:hep-th/9408074}.

\bibitem{KapustinWitten2006} A.~Kapustin and E.~Witten,
``Electric-magnetic duality and the geometric Langlands program,''
Commun.\ Num.\ Theor.\ Phys.\ \textbf{1} (2007) 1,
\href{https://arxiv.org/abs/hep-th/0604151}{arXiv:hep-th/0604151}.

\bibitem{Evans1994b} J.~M.~Evans,
``Auxiliary fields for super Yang--Mills from division algebras,''
Lect.\ Notes Phys.\ \textbf{447} (1995) 218,
\href{https://arxiv.org/abs/hep-th/9410239}{arXiv:hep-th/9410239}.
\end{thebibliography}
\end{document}